\documentclass{jfm}
\usepackage{lineno}
\DeclareMathAlphabet\mathbfcal{OMS}{cmsy}{b}{n}
\usepackage{amssymb}
\usepackage{amsmath}
\usepackage{amssymb}
\usepackage{graphicx}
\usepackage{graphicx}
\usepackage{caption}
\usepackage{subcaption}
\usepackage{newtxtext}
\usepackage{newtxmath}
\usepackage{natbib}
\usepackage{hyperref}
\usepackage{mdframed}
\usepackage{xcolor}
\hypersetup{
    colorlinks = true,
    urlcolor   = blue,
    citecolor  = black,
}

\newcommand{\RomanNumeralCaps}[1]
\usepackage[toc,page]{appendix}

\usepackage{dashbox}

\usepackage{float}
\usepackage{amsmath}
\usepackage{mathtools}
\usepackage{comment}
\usepackage{epstopdf, epsfig}
\usepackage{dirtytalk}

\title{Countering Gravity with Electrostatic Potential in Marangoni Instability of Thin Films: From Pillaring to Pinch-Off}%

\author{B. Dinesh\aff{1}\corresp{\email{dinesh.che@iitbhu.ac.in}},
 T. Corbin \aff{2} \and R. Narayanan\aff{2}}

\affiliation{\aff{1}Department of Chemical Engineering and Technology, IIT-BHU, Varanasi, UP 221005, India
\aff{2}Department of Chemical Engineering, University of Florida, Gainesville, FL 32611, USA
}

\begin{document}
\maketitle
%\linenumbers
\begin{abstract}

Can a DC electric field compensate for gravity in Marangoni instability, not only at its onset but also during the subsequent nonlinear evolution of a liquid interface? This question motivates our investigation of a thin, perfectly conducting liquid heated from below and bounded above by a hydrodynamically passive dielectric gas. Previous work established that electrostatic forcing can offset gravitational stabilization at linear onset in the absence of thermocapillary effects. Here, we examine whether such compensation persists when Marangoni stresses are present and whether it can reproduce aspects of reduced-gravity interfacial dynamics. Linear stability analysis of the full governing equations shows that increasing the applied DC potential lowers the critical Marangoni number, particularly for long-wavelength disturbances, and can induce instability even without destabilizing thermal forcing. To investigate nonlinear evolution, we employ a weighted-residual integral-boundary-layer (WRIBL) model retaining inertia. The calculations reveal two competing outcomes: thermocapillary forcing promotes film thinning toward asymptotic dry-out, whereas electrostatic forcing promotes liquid pillars that can reach the upper electrode in finite time. Under combined forcing, the outcome depends on the relative strengths of the two mechanisms and the thicknesses of the liquid and dielectric layers.
These findings demonstrate that DC electrostatic forcing can compensate for gravitational stabilization at onset and reproduce selected features of reduced-gravity nonlinear dynamics, providing a promising basis for terrestrial experiments that simulate aspects of microgravity.
\end{abstract}
\section{Introduction}\label{intro}

The principal objective of this study is to determine whether an imposed DC electrostatic field can offset the stabilizing influence of gravity on Marangoni instability, both at the onset of instability and during the subsequent nonlinear evolution of a liquid interface. It is already known that, without Marangoni forcing, DC electrostatic stresses can counteract gravitational stabilization in the linear stability problem \citep{dinesh2021nature}. Whether this compensation persists when thermocapillary stresses are present, and whether it extends to nonlinear interface dynamics, are the questions addressed here. The practical motivation is to assess the feasibility of simulating reduced-gravity interfacial phenomena in experiments performed on Earth.

This question is nontrivial because gravity acts as a body force, the DC field imposes a normal Maxwell stress, and Marangoni forcing acts through tangential surface-tension gradients. Compensation in a neutral stability condition therefore does not by itself establish that the subsequent evolution will mimic a film under reduced gravity. We investigate both the critical Marangoni number and the nonlinear competition between film thinning or dry-out and liquid pillar formation.

\begin{figure}
\centering
\includegraphics[width=\textwidth]{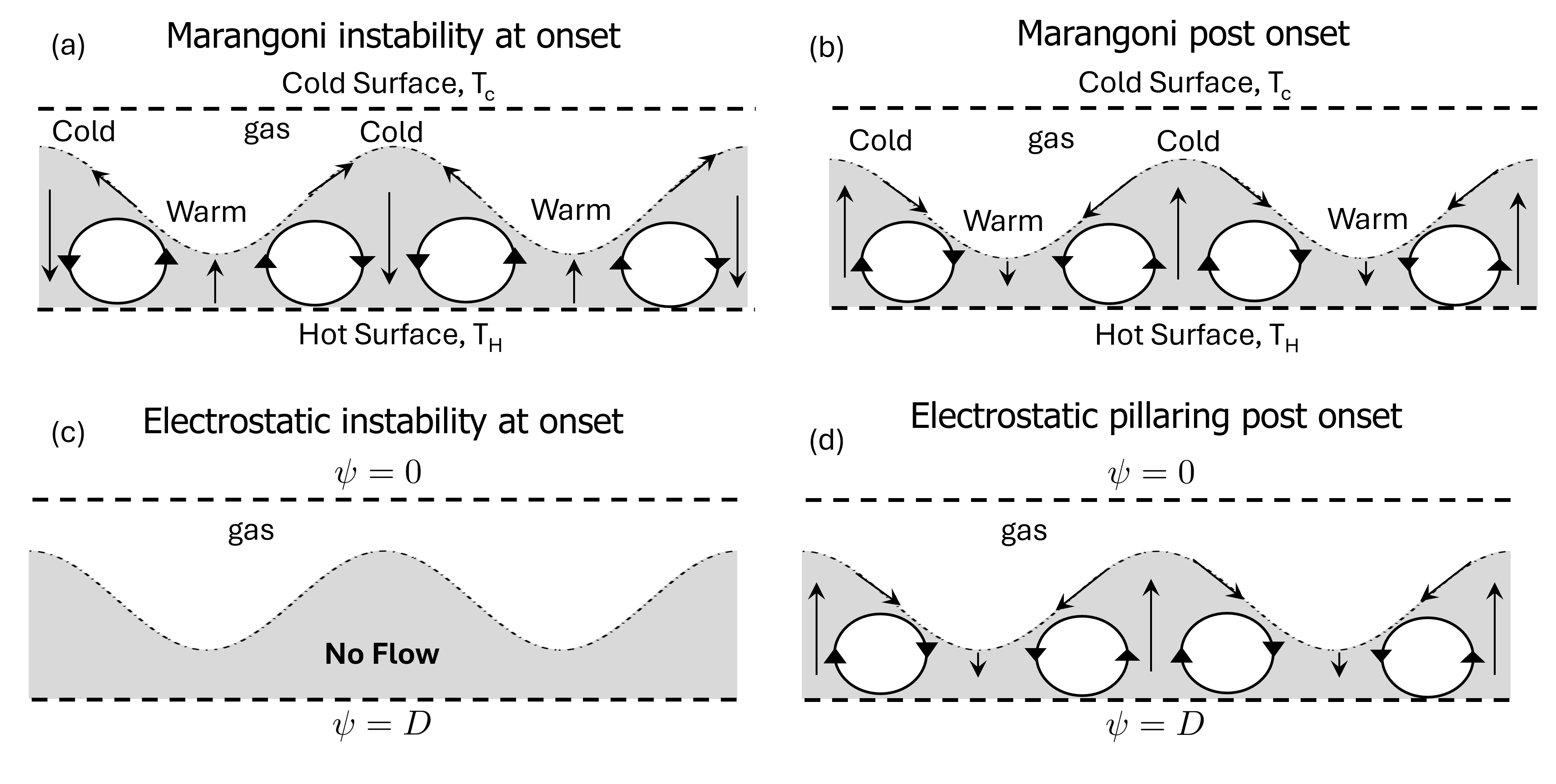}
  \caption{A comic showing the flow direction in the fluid and along the interface at a crest and a trough for four different cases. Panel (a) shows the flow direction for the case of Marangoni instability at the onset of the instability under neutral conditions where the lower boundary is heated with the upper boundary cooled. Panel (b) indicates the flow direction for the case of Marangoni instability post-onset. Panel (c) depicts no-flow at the onset of electrostatic instability. Ultimately, panel (d) shows the flow-driven post-onset behavior for electrostatic instability.}
  \label{figflow}
\end{figure}

The classical thermocapillary instability of a liquid layer heated from below was analyzed by \citet{pearson1958convection}. Short-wavelength disturbances may lead to saturated convective states (Smith 1966; Sarma 1987), whereas long-wavelength disturbances can produce large interface deformations and eventual film thinning or dry-out \citep{scriven1964cellular,vanhook_schatz_swift_mccormick_swinney_1997}. Even when buoyancy-driven convection is negligible in a thin layer, gravity continues to stabilize interfacial deformation. Figure~\ref{figflow}(a,b) depicts the onset and post-onset Marangoni flow patterns, including reversal of the near-surface flow as a trough develops. Here, nonlinear interactions govern the ensuing evolution \citep{boos1999cascade}.

For a perfectly conducting liquid beneath a dielectric gas, the imposed DC field resides in the dielectric and acts through the normal Maxwell stress at the interface \citep{saville1997elec}. In the absence of thermocapillary forcing, \citet{dinesh2021nature} established the long-wave linear compensation of gravitational stabilization by DC forcing. They also identified a subcritical pure electrostatic instability with a deformed neutral interface but no accompanying velocity or pressure perturbations. Beyond onset, electrostatic forcing can lead to pillar formation, a behavior related to earlier studies of electrically driven interfaces \citep{taylor1965stability,chou1999lithographically,roberts2009ac,gambhire2012role,papageorgiou2019film}. Figure~\ref{figflow}(c,d) contrasts electrostatic onset and post-onset flow with the Marangoni cases. The distinct forcing mechanisms make nonlinear equivalence to reduced gravity a question to be tested, not presumed.

The known gravity--DC compensation result provides the starting point for the present study. For a perfectly conducting liquid--dielectric bilayer without thermocapillary forcing, \citet{dinesh2021nature} obtained the neutral condition
\begin{equation}\label{eqpot1}
    B_{\mathcal{G}} + k^2 = \frac{B_{\mathcal{D}}\,k\,\coth(k\mathcal{H})}{\mathcal{H}^2}.
\end{equation}
Here, $B_{\mathcal{D}}=\frac{\epsilon\epsilon_{0}D^{2}}{H^*\gamma}$ is the electric Bond number and $B_{\mathcal{G}}=\frac{\rho g H^{*2}}{\gamma}$ is the gravitational Bond number. The remaining quantities are the disturbance wavenumber $k$, relative permittivity $\epsilon$, vacuum permittivity $\epsilon_0$, applied potential difference $D$, liquid density $\rho$, surface tension $\gamma$, conducting-layer thickness $H^*$, and dielectric-to-conducting thickness ratio $\mathcal{H}=H/H^*$. In the long-wavelength limit, equation~\eqref{eqpot1} becomes
\begin{equation}\label{eqpot2}
    B_{\mathcal{G}} + k^2 = \frac{B_{\mathcal{D}}}{\mathcal{H}^3}.
\end{equation}
Equation~\eqref{eqpot2} explicitly shows how the electrostatic contribution can balance gravitational stabilization at neutral stability. It does not, however, establish that a DC field reproduces the nonlinear behavior of a film in reduced gravity, gravity being a body force.

\begin{figure}
\centering
\begin{subfigure}{\textwidth}
  \centering
  \includegraphics[width=12cm]{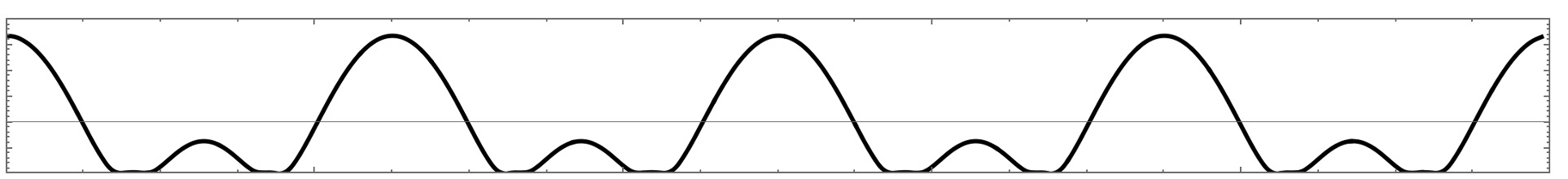}
  \caption{ }
  \label{fig2a}
\end{subfigure}

\begin{subfigure}{\textwidth}
  \centering
  \includegraphics[width=12cm]{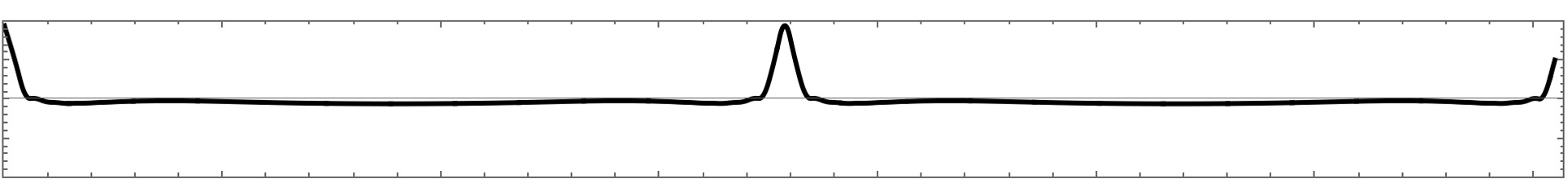}
  \caption{ }
  \label{fig2b}
\end{subfigure}
\caption{Nonlinear evolution of the interface leading to (a) pinch-off and (b) pillaring.}
\label{figcomic_1}
\end{figure}

Figure~\ref{figcomic_1} illustrates the two nonlinear outcomes; thinning toward a dry spot or pinch-off in panel (a), and contact of a growing crest with the upper electrode (pillaring) in panel (b). In the present continuum model, pinch-off denotes the approach of local film thickness to zero; molecular-scale disjoining pressures and other microscopic rupture processes are not included. Distinguishing these outcomes is essential because agreement in linear onset conditions need not imply agreement in the subsequent nonlinear dynamics.

To address both regimes, we first perform a linear stability analysis of the full governing equations and then use a long-wave weighted-residual integral-boundary-layer (WRIBL) formulation retaining inertia to follow nonlinear deformation. WRIBL models have been developed for non-isothermal films with convective heat transport \citep{cellier2020new}, electrically forced films \citep{wray2017accurate,rohlfs2021effect}, electric-field control of interfacial shape \citep{wray2022electrostatic}, and coupled electrohydrodynamic and Marangoni effects in surfactant-laden droplets \citep{goel2023reduced}. Here we apply this approach to a heated perfect conductor beneath a hydrodynamically passive dielectric gas, deliberately excluding temperature-dependent electrical properties so as to isolate the interaction between tangential thermocapillary and normal electrostatic stresses.

The subsequent analysis shows that increasing the DC potential lowers the critical Marangoni number and can move the onset into an electrostatically dominated regime. The nonlinear calculations then distinguish finite-time pillaring from asymptotic thinning, with the outcome depending on the forcing and layer thicknesses. These results allow us to assess what gravitational compensation at onset does, and whether or not it implies reduced-gravity simulation beyond onset.

Section~2 presents the governing equations, arbitrary-wavenumber linear stability analysis, long-wave approximation, and comparison with the linearized WRIBL model. Section~3 examines nonlinear evolution and the conditions for pillaring and dry-out. The final section summarizes the implications for DC compensation of gravity in thermocapillary systems.

\section{Mathematical Model and Linear Stability Results }\label{sec_math}
\begin{figure}
    \centering
     \includegraphics[width=12cm]{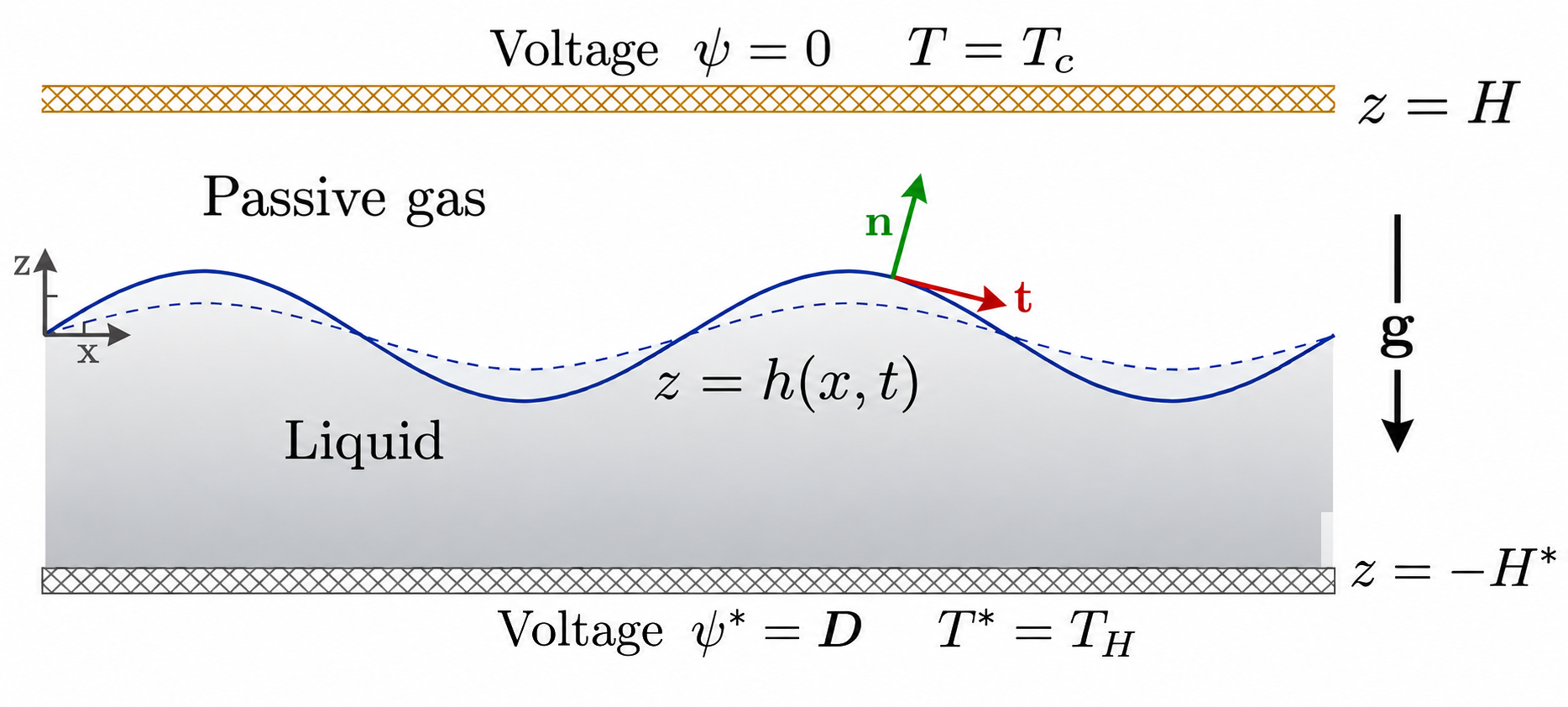}
    \caption{Schematic of a perfect conductor-dielectric fluid pair subjected to the Marangoni instability and an electrostatic potential. The liquid is heated via a bottom wall at fixed temperature $T_H$ and cooled via the ambient (hydrodynamically passive) gas (perfect dielectric) which is bounded above by a wall held at a temperature $T_c<T_H$. Here, $D$ is the potential drop across the plates. $W^{*}$ is the width of the perfect conductor-dielectric fluid pair.}
    \label{fig1}
\end{figure}

Figure \ref{fig1} represents the schematic of the physical problem where a perfectly conducting liquid, represented by an asterisk, underlies a dielectric fluid taken to be a hydrodynamically passive gas, in a 2-D configuration. The lower and upper boundaries are stationary, horizontal, impermeable solid electrodes, of width $W^{*}$. The vertical coordinate is measured upward, opposite to gravity; the undisturbed liquid--gas surface is at $z=0$, the lower electrode is at $z=-H^*$, and the upper electrode at $z=H$. The liquid is treated as an incompressible perfect electrical conductor with constant material properties. The gas is treated as being hydrodynamically passive and modeled as a perfect dielectric with constant permittivity. Thus, the electric field vanishes inside the conducting liquid and the imposed voltage acts mechanically through the normal Maxwell traction at the surface, rather than through an electrical body force in the liquid. The thermal and electrical assumptions distinguish the present configuration from electroconvection models with temperature-dependent permittivity or conductivity.
 
\par The lower plate is heated at a temperature $T_{H}$ while the ambient gas is bounded above by a plate held at a temperature $T_{C}$. Newton's law of cooling is assumed to hold at the free surface. The gas is treated as thermally conducting but without gas-phase advection. The temperature-dependent surface tension produces a tangential Marangoni stress, while the applied voltage produces a normal electrostatic stress. Note that density gradients are neglected in this model. This is reasonable for thin liquid layers considered here, for which the ratio of buoyancy effects to surface-tension gradient effects is small.

The motion of the perfect conductor is governed by the continuity and Navier-Stokes equations, while the temperature field of the system is governed by the energy equation, i.e., 
\begin{equation}\label{eq2_1}
\mathbf{\nabla}\boldsymbol{\cdot}\mathbf{v}^{*} =0,\:\:\rho \Bigl(\frac{\partial \mathbf{v^*}}{\partial t}+\mathbf{v^*}\cdot\nabla \mathbf{v^*
}\Bigr) =\nabla \boldsymbol{\boldsymbol{\cdot}} \mathbfcal{T}^{*}  + \mu \nabla^2 \mathbf{v^*} - \rho g\,\mathbf{e_z}
\end{equation}
and
\begin{equation}\label{eq2_3}
 \rho C_v \Bigl(\frac{\partial T^*}{\partial t}+\mathbf{v^*}\cdot\mathbf{\nabla T^*}
\Bigr) = \lambda{\nabla^{2}} T^*.
\end{equation}
where $\rho$ is the density, $\mu$ is the viscosity, $C_v$ is the specific heat and $\lambda$ is the thermal conductivity of the perfect conductor fluid. In equations \eqref{eq2_1}, $\mathbf{e_z}$ is the unit vector in the $z-$direction.  The stress tensor $\mathbfcal{T}^{*}$ consists of the hydrodynamic stress and the Maxwell stress and is given by 
\begin{equation}
 \mathbfcal{T}^{*}= \mathbfcal{T}^{*H}+\mathbf{T}^{*M}  
\end{equation}
where the hydrodynamic stress is given by
\begin{equation}
 \mathbfcal{T}^{*H}= -p^* \mathbf{I}+\mu \Bigl(\mathbf{\nabla v^*}+\mathbf{\nabla v^*}^T\Bigr).   
\end{equation}
The dimensional form of the Maxwell stress tensor, i.e., $\mathbf{T}^{*M}$, (cf. \cite{saville1997elec}), is given by 
\begin{equation}
    \mathbf{T}^{*M}= \epsilon \epsilon_{0} \mathbf{E}^{*}\mathbf{E}^{*}-\frac{1}{2}\epsilon \epsilon_{0} (\mathbf{E}^{*} \boldsymbol{\boldsymbol{\cdot}} \mathbf{E}^{*}) \mathbf{I}
\end{equation} 
where $\mathbf{E}^{*}=-\nabla \psi^{*}$ is the electric field, $\epsilon$ is the relative permittivity of the fluid and $\epsilon_{0}$ is the permittivity of free space. We note that $\mathbf{E}^{*}=\mathbf{0}$ holds in the pure conductive fluid. In addition, it can be shown, that for a perfect conductor and a perfect dielectric bilayer that $\nabla \boldsymbol{\boldsymbol{\cdot}} \mathbf{T}^{*M}=0 $ and therefore 
the electric field contributes no bulk force within either homogeneous phase; its mechanical influence on the liquid appears in the interfacial stress balance. The use of a perfect conductor is an idealization intended to isolate the coupling between tangential thermocapillary stresses and normal Maxwell stresses.

At the bottom wall, $z$=$-H^*$, we impose no-slip and no-penetration conditions for velocity and a Dirichlet condition for temperature, i.e., $\mathbf{v^*}=\mathbf{0}\:\:\:\: \textrm{and}\:\quad T^*=T_H$.
At the impenetrable surface, $z=h(x,t)$, the jump mass balance yields $(\mathbf{v^*}- \mathbf{u^*})\cdot \mathbf{n}=0$,
for which the surface speed, $\mathbf{u^*} \cdot \mathbf{n}$, the unit normal, $\mathbf{n}$, and unit tangent vector, $\mathbf{t}$, are given by
\begin{equation}\label{eq2_5}
  \mathbf{u}^{*}\cdot \mathbf{n}=\frac{\frac{\partial h}{\partial t}}{\left(1+\left(\frac{\partial h}{\partial x}\right)^{2} \right)^{\frac{1}{2}}},\:\:\mathbf{n}= \frac{-\frac{\partial h}{\partial x}\: \mathbf{e_{x}} +\mathbf{e_z}}{\left(1+\left(\frac{\partial h}{\partial x}\right)^2 \right)^{\frac{1}{2}}}, \:\:\: \mathbf{t}= \frac{\mathbf{e_x}+\frac{\partial h}{\partial x} \:\mathbf{e_{z}} }{\left(1+\left(\frac{\partial h}{\partial x}\right)^2 \right)^{\frac{1}{2}}},
\end{equation}
where, constant fluid volume requires $\int_{0}^{W^{*}} h(x,t) \,dx=$ constant. 
\par The fluid loses heat from the free surface through a purely conducting gas layer, via Newton's law of cooling. This is given by $\alpha (T^*-T_{C})=-\lambda \nabla T^*\cdot\mathbf{n}$.
The heat transfer coefficient, $\alpha$, is defined via $\alpha=\lambda_a/H$,  Here $\lambda_a$ and $H$ are the thermal conductivity and height of the gas layer. 

The force balance at the surface is 
\begin{equation}\label{eq2_7}
    \mathbf{n} \cdot \mathbfcal{T}^{*H}+\Bigl(\textbf{n}\boldsymbol{\cdot}\mathbf{T}^{*M}\Bigr)-\Bigl(\textbf{n}\boldsymbol{\cdot}\mathbf{T}^{M}\Bigr)+\gamma\:\mathbf{n} \nabla \cdot\mathbf{n}-\mathbf{\nabla_{s} \gamma}=0,
\end{equation}
where we have noted that $\mathbf{T}^{*M}$ equals zero, because the lower fluid is a perfect conductor. In equation \eqref{eq2_7}, $\mathbf{\nabla_s}$ is the surface gradient operator and is given by $\mathbf{\nabla}-\mathbf{n (n \cdot\nabla)}$ and $\gamma$ is the surface tension.
\par The potential in the perfect dielectric is governed by the equation
\begin{equation}
   \nabla^{2} \psi=0.
\end{equation}
The corresponding boundary conditions for the potential are $\psi=D$ at $z=h(x,t)$ and $\psi=0$ at $z=H$.
To couple the momentum and heat equations, the surface tension, $\gamma$, is assumed to be linearly dependent on temperature and given by 
\begin{equation}
      \gamma=\gamma_{0}-\gamma_{T}(T^{*}-T_{i0}), 
\end{equation}
where $\gamma_{0}$ corresponds to the surface tension in the reference base state or conductive state, \(\gamma_T\) represents the change in surface tension for a corresponding change in temperature, and $T_{i0}$ is the surface temperature in the reference base or conductive state.  We now proceed to obtain the non-dimensional governing equations.

\subsection{Dimensionless governing equations}\label{sec_math}
The following characteristic scales are used to obtain non-dimensionalized variables.
\begin{equation}
\begin{split}
x_{ch}=W^*,\: z_{ch}=H^*,\:u_{ch}=U, \: w_{ch}=\delta U, \:  t_{ch}= \frac{H^*}{\delta U},\:p_{ch}= \frac{\mu U}{H^*},\: \mbox{and}\: \psi_{ch}=D,
\end{split}
\end{equation}
here the subscript ``ch" corresponds to the characteristic scales and $U=\sqrt{\frac{\gamma}{\rho H^{*}}}$ is a characteristic horizontal velocity.  Observe that we render $x$ and $z$ dimensionless using $W^{*}$ and $H^*$ respectively. This leads to a length scale separation parameter, $\delta$, given by $\delta=H^*/W^{*}$, which will play a role when we consider the long-wave limit of the problem in section \ref{long_wave_eq}. The dimensionless temperature, $T$ is written relative to the interfacial temperature in the base state, $T_{i0}$, and scaled with respect to $\Delta T^{*}$, where $\Delta T^{*}=T_{H}-T_{i0}$. This means that $T \equiv (T^{*}-T_{i0})/\Delta T^{*}$.
Upon non-dimensionalizing the governing equations and writing $x/x_{ch}$ as $x$, $z/z_{ch}$ as $z$ and $t/t_{ch}$ as $t$, and removing all asterisks, we get
\newline
\begin{equation}\label{eq2_9}
\frac{\partial u}{\partial x}+\frac{\partial w}{\partial z}=0,
\end{equation}
\begin{equation}\label{eq2_91}
\:\:\delta Re \left(\frac{\partial u}{\partial t}+ u\frac{\partial u}{\partial x} +w\frac{\partial u}{\partial z}\right) = -\delta \frac{\partial p}{\partial x} + \delta^2\frac{\partial^2 u}{\partial x^2} +\frac{\partial^2 u}{\partial z^2},
\end{equation}
\begin{equation}\label{NSz}
\delta^3 Re \left(\frac{\partial w}{\partial t}+ u\frac{\partial w}{\partial x} +w\frac{\partial w}{\partial z}\right) = -\delta \frac{\partial p}{\partial z} + \delta^4\frac{\partial^2 w}{\partial x^2} +\delta^2\frac{\partial^2 w}{\partial z^2}-\delta \mathcal{G},
\end{equation}
and
\begin{equation}\label{eqene}
\delta\, Re\, Pr\left(\frac{\partial T}{\partial t}+ u\frac{\partial T}{\partial x} +w\frac{\partial T}{\partial z}\right) = \delta^2\frac{\partial^2 T}{\partial x^2} +\frac{\partial^2 T}{\partial z^2},
\end{equation}
where $Re=\rho U H^*/\mu$ is the Reynolds number (i.e., the reciprocal of the Ohnesorge number) and $\mathcal{G}=\rho g (H^{*})^{2}/\mu U$.  The scaled boundary conditions at the bottom wall, $z=-1$, are $u=0$, $w=0$ and $T=1$.
The non-dimensional form of the mass balance at the impenetrable surface, $z=h(x,t)$, along with the tangential and normal force balance conditions are 
\begin{equation}
\delta w-\delta u \frac{\partial h}{\partial x} = \delta \frac{\partial h}{\partial t},   
\end{equation}
\begin{equation}
\begin{split}
\left(\frac{\partial u}{\partial z}+\delta^2 \frac{\partial w}{\partial x}\right)\left(1-\delta^2 \Bigl(\frac{\partial h}{\partial x}\Bigr)^2\right)+ 4 \delta^2 \frac{\partial w}{\partial z}\frac{\partial h}{\partial x} \\=-\delta Ma \Bigl(\frac{\partial T}{\partial x}+\frac{\partial T}{\partial z}\frac{\partial h}{\partial x}\Bigr)\Bigl[1+\delta^2\Bigl(\frac{\partial h}{\partial x}\Bigr)^2\Bigr]^{\frac{1}{2}},
\end{split}
\end{equation}
and
\begin{equation}
\begin{split}
-\delta p +2 \delta^2\left[ \frac{\partial w}{\partial z}\left(1-\delta^2 \Bigl(\frac{\partial h}{\partial x}\Bigr)^2\right)-\left(\frac{\partial u}{\partial z}+\delta^2\frac{\partial w}{\partial x}\right)\left(\frac{\partial h}{\partial x}\right)\right]\Bigl[ 1+\delta^2\Bigl(\frac{\partial h}{\partial x}\Bigr)^{2}\Bigr]^{-1}\\-\left(\mathbf{T}^{M}\mathbf{\boldsymbol{\cdot}}\mathbf{n}\right)\boldsymbol{\cdot}\mathbf{n}=
\delta^3 \Bigl(\frac{1}{Ca}-Ma T\Bigr)\frac{\partial^2 h}{\partial x^2}\Bigl[ 1+\delta^2\Bigl(\frac{\partial h}{\partial x}\Bigr)^2\Bigr]^{-\frac{3}{2}},
\end{split}
\end{equation}
where $Ca=\mu U/\gamma$ and $Ma=\gamma_T \Delta T^{*}/\mu U$ are the Capillary number and Marangoni number respectively. Observe that the velocity scale is not determined by setting $Ma = 1$, because our forthcoming analysis also includes cases with $Ma = 0$, for which we examine the pure electrostatically driven instability. Instead, we adopt the velocity scale defined by $Re\,Ca = 1$, which is more general and applies uniformly across all cases considered.

The normal component of the Maxwell stress in dimensionless form can be written as 
\begin{equation}
\left(\mathbf{T}^{M}\mathbf{\boldsymbol{\cdot}}\mathbf{n}\right)\boldsymbol{\cdot}\mathbf{n}=\frac{\boldsymbol{\mathcal{D}}}{2}\left[\left(\nabla \psi\boldsymbol{\cdot}\mathbf{n}\right)^{2}-\left(\nabla \psi\boldsymbol{\cdot}\mathbf{t}\right)^{2}\right]
\end{equation}
where $\boldsymbol{\mathcal{D}}=\epsilon\epsilon_{0}D^{2}/H^{*}\mu U$.  The Newton's law of cooling at the free surface becomes
\begin{equation}\label{ThetaCC}
Bi\:( T-T_{C}) + \left(\frac{\partial T}{\partial z}-\delta^2\frac{\partial T}{\partial x}\frac{\partial h}{\partial x}\right)\left[ 1+\delta^2\left(\frac{\partial h}{\partial x}\right)^2\right]^{-\frac{1}{2}}=0,
\end{equation}
where $T_C$ replaces $(T_C-T_{i0})/\Delta T^{*}$ and where $Bi=\alpha\:H^*/\lambda$ is the Biot number.
The dimensionless potential in the dielectric layer satisfies,
\begin{equation}\label{eq2_21}
    \frac{\partial^{2} \psi}{\partial z^{2}}+\delta^{2}\frac{\partial^{2} \psi}{\partial x^{2}}=0
\end{equation}
The corresponding boundary conditions are $\psi=1$ and $\psi=0$ at $z=h(x,t)$ and $z=\mathcal{H}$, where $\mathcal{H}=H/H^{*}$. Observe that  $\mathcal{G}\, Ca=B_{\mathcal{G}}$ and $\mathcal{D} Ca=B_{\mathcal{D}}$, two groups that were introduced in Section \ref{intro}.

\par In what follows, we shall consider the nonlinear equations \eqref{eq2_9}-\eqref{ThetaCC} in different limits. In section \ref{any_wave}, we discuss the stability analysis via the general or arbitrary wavenumber model by choosing $H^*$ to be the common length scale for the horizontal and vertical directions. This amounts to setting $\delta=1$ in the above equations without any loss of generality, but noting that the variable $x$ now runs from $0$ to $W$ where $W$ is the scaled width, $W^{*}/H^{*}$. By contrast, when considering the long-wave limit we will retain the original scaling but then take $\delta{\ll}1$. Comparing the neutral conditions from these two descriptions provides a check on the range of validity of the reduced model. 

\subsection{Linear stability analysis for arbitrary wave disturbances}\label{any_wave}

The linear stability analysis refers to the normal-mode analysis of the linearized governing equations, with no long-wave truncation imposed on the disturbance wavenumber. This is the reference calculation against which the forthcoming WRIBL linear neutral curve is compared (cf. Section \ref{WRIBL_linear}). Small perturbations, $\mathbf{\psi}_{1}$, $\mathbf{v}_{1}$, $p_{1}$, $T_{1}$ and $h_{1}$ are introduced about the quiescent base state, via the expansion 
\begin{equation}\label{eq:3.1}
\psi\left(x,z,t\right)=\psi_{0}+\psi_{1}\left(z\right) e^{\sigma t+ikx}
\end{equation} 
and similar forms for $\mathbf{v}$,   $p$ and $h$. Here, $k$ is the wave number of the disturbance and the subscript $``0"$ represents the base-state fields. To obtain the neutral stability state, we take the growth constant, $\sigma$, in the above expansion to be zero. For a periodic domain of prescribed dimensionless width $W$, the admissible wavenumbers are discrete, $k_n=2n\pi/W$ ($n=1,2,\ldots$), and the smallest nonzero wavenumber is $k_1=2\pi/W$. Note that the volume constraint requiring that  $\int_{0}^{W} h_{1} \,dx=0$ is automatically satisfied in this linear approximation. 

 In the base state, we have 
\begin{equation}
    \frac{dp_{0}}{dz}=-B_\mathcal{G}\, Ca\:\:\mbox{and}\:\:\psi_{0}=1-\frac{z}{\mathcal{H}}.
\end{equation}
As the perturbed velocities, temperature and potential fields are non-zero, we first calculate the perturbed vertical component of the velocity field and the temperature field from the governing equations \eqref{eq2_9}-\eqref{ThetaCC} by eliminating pressure and the $x-$component of velocity (cf. Appendix \ref{appendixa}). Second, the perturbed potential is calculated from its governing equation and the corresponding boundary conditions. Third, we eliminate pressure in terms of the $z-$ component of velocity in the normal force balance. Finally, we substitute the perturbed $z-$component velocity and the perturbed potential in the normal force balance equation and obtain an expression for the critical Marangoni number, $Ma_c$, viz. 

\begin{equation}\label{neutral_1}
\begin{split}
Ma_c=-[8 k (2 Bi k \sinh (k)+Bi \cosh (k)-Bi \cosh (k) \cosh (2 k)+2 k^2 \cosh (k)-k \sinh (k)-\\k \sinh (k) \cosh (2 k)) (B_{\mathcal{G}} \mathcal{H}^2-B_{\mathcal{D}} k \coth (\mathcal{H} k)+H^2 k^2)]/[
-2 B_{\mathcal{G}} \mathcal{H}^2 k^3 Pr Re \cosh (k)-\\B_{\mathcal{G}} \mathcal{H}^2 Pr Re \sinh (k)+B_{\mathcal{G}} \mathcal{H}^2 Pr Re \sinh (k) \cosh (2 k)+2 B_{\mathcal{D}} k^4 Pr Re \cosh (k) \coth (\mathcal{H} k)+\\
B_{\mathcal{D}} k Pr Re \sinh (k) \coth (\mathcal{H} k)-B_{\mathcal{D}} k Pr Re \sinh (k) \cosh (2 k) \coth (\mathcal{H} k)+16 Ca \mathcal{H}^2 k^5 \cosh (k)\\
-2 \mathcal{H}^2 k^5 Pr Re \cosh (k)-\mathcal{H}^2 k^2 Pr Re \sinh (k)+\mathcal{H}^2 k^2 Pr Re \sinh (k) \cosh (2 k)].
\end{split}
\end{equation}
This can be conveniently rewritten as 
\begin{equation}\label{MaPrRe}
Ma_c Pr\,Re = -\frac{8kA(k)Q(k)}{C(k)Q(k)+\dfrac{16Ca\,\mathcal{H}^2k^5\cosh k}{Pr\,Re}}
\
\end{equation}

with
\begin{equation}
\begin{aligned}
A(k)={}&2Bi\,k\sinh k+Bi\cosh k-Bi\cosh k\cosh(2k)\\
&+2k^2\cosh k-k\sinh k-k\sinh k\cosh(2k),
\end{aligned}
\end{equation}

\begin{equation}
C(k)=-2k^3\cosh k-\sinh k+\sinh k\cosh(2k),
\end{equation}
and with
\begin{equation}
Q(k)=\mathcal{H}^2(B_G+k^2)-B_Dk\coth(\mathcal{H}k)
\end{equation}\\
The reciprocal of  Equation \ref{MaPrRe} leads to a convenient form, i.e.,
\begin{equation}\label{MaInv}
\frac{1}{Ma_c Pr\,Re}
=\underbrace{-\frac{C(k)}{8kA(k)}}_{\text{Independent of }Ca}-~
\underbrace{\frac{2Ca\,\mathcal{H}^2k^4\cosh k}{Pr\,Re\,A(k)Q(k)}}_{\text{Explicitly proportional to }Ca}
\end{equation}

\begin{table}
\centering
\begin{tabular}{l@{\hspace{2cm}}l}
\hline
\textbf{Physical property} & \textbf{Value} \\
\hline
$\rho$ & $1095.5~\mathrm{kg~m^{-3}}$ \\
$\mu$ & $2\times 10^{-3}~\mathrm{kg~m^{-1}~s^{-1}}$ \\
$H^{*}$ thickness of perfect conductor & $0.5-1 \times 10^{-3}~m$ \\
$H$ thickness of perfect dielectric & $0.5-3 \times 10^{-3}~m$ \\
$\gamma$ & $0.043 \mathrm{N~m^{-1}}$ \\
$\epsilon_{0}$ & $8.85\times 10^{-12}$ \\
$c_p$ & $1.95 \times 10^{3}$ \\
$\gamma_T$ & $0.06 \times 10^{-3}~\mathrm{N~m~K^{-1}}$ \\
$\Delta T$ & $10~\mathrm{K}$ \\
$\lambda$ & $0.2~\mathrm{W}\mathrm{m}^{-1}\mathrm{K}^{-1}$\\
$\epsilon$ & $47$\\
$\mathcal{K}$ & $\lambda/\rho c_{p}=9.4\times 10^{-8}$\\
$\lambda_a$& $0.026~\mathrm{W}\mathrm{m}^{-1}\mathrm{K}^{-1}$\\
\hline
\end{tabular}
\caption{Thermophysical properties of Dimethyl sulfoxide (DMSO) \citep{DMSO}.}
\label{table_1}
\end{table}
\par The right hand side of Equation \ref{MaInv} depicts two terms. The first is independent of $Ca$ and is the contribution when the surface is assumed to be non-deflecting \citep{pearson1958convection}. The second is entirely due to surface deflection. Unsurprisingly, the effects of gravitational and DC fields, seen via $B_{\mathcal{G}}$ and $B_{\mathcal{D}}$, act on surface deflections and thus appear only in the second term. The neutral curve computed for different cases of $B_{\mathcal{G}}$ and $B_{\mathcal{D}}$ are displayed as a continuous function of $k$ to expose its long- and short-wave branches; for any particular periodic domain, however, only the discrete values $k_n=2n\pi/W$ are physically admissible. Thus, the threshold relevant to a finite domain is the smallest critical Marangoni number evaluated over these admissible modes, rather than necessarily the minimum of the continuous neutral curve. In particular, if the long-wave branch evaluated at $k_1$ lies below the short-wave minimum, the first unstable mode is a long wave even though a separate short-wave minimum exists. Conversely, a sufficiently narrow domain may exclude the long waves altogether. The width must therefore be specified when identifying the mode that becomes unstable first.

The neutral curves obtained from Equation \eqref{MaPrRe} using the properties and dimensionless parameters in Tables \ref{table_1} and \ref{table_2} illustrate the competing effects of gravity, capillarity, thermocapillarity, and the applied electric field (cf. Figure \ref{fig2a}). In the absence of an electric field, $Ma_c$ is largest in the long-wave limit and initially decreases with increasing $k$. Applying a DC potential opposes gravitational stabilization most strongly at small wavenumbers, lowering $Ma_c$ and, for sufficiently strong fields, making it negative. The electric field also changes the shape of the long-wave branch: when its effect balances gravity, $Ma_c$ vanishes as $k\to 0$ and develops a maximum at a finite wavenumber.

\begin{figure}
\centering
\begin{subfigure}{\textwidth}
  \centering
  \includegraphics[width=12cm]{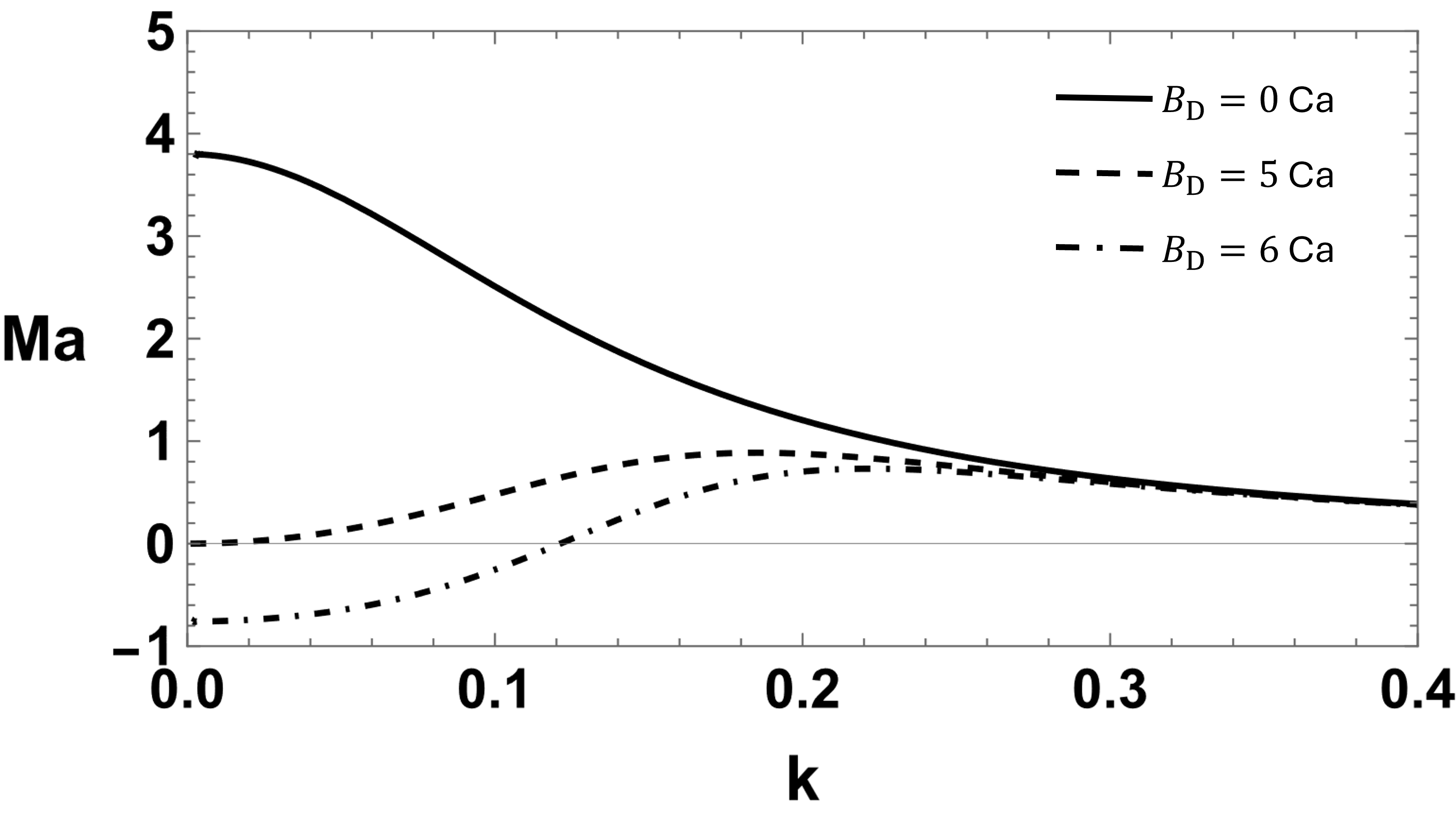}
  \caption{ }
  \label{fig2a}
\end{subfigure}
\begin{subfigure}{\textwidth}
  \centering
 \includegraphics[width=12cm]{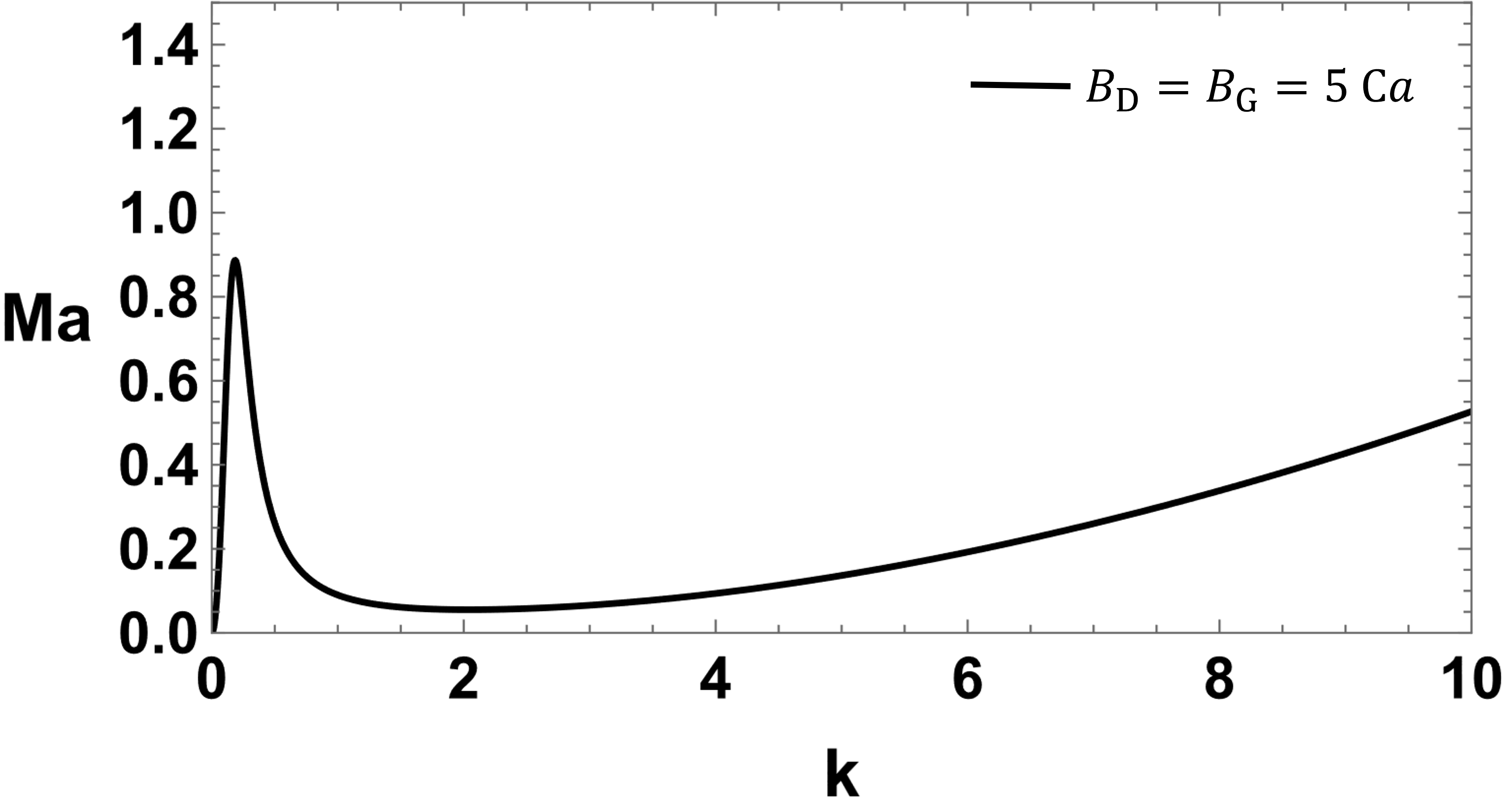}
  \caption{ }
  \label{fig2b}
\end{subfigure}
\caption{Dimensionless Marangoni number $(Ma)$ versus the wavenumber ($k$) is shown for (a) arbitrary wave model $(\mathcal{H}=1$, $Bi=0.14$, $B_{\mathcal{G}}=5 Ca$, $Ca=1/Re$, $Pr=22$, $Re=70)$ for $B_\mathcal{D}=0$ (solid curve), $B_{\mathcal{D}}=5Ca$ (dashed curve) and $B_\mathcal{D}=6~Ca$ (dot-dashed curve) (b) Enlargement of Ma versus $k$ curve showing the initial and final rise for the case of $B_{\mathcal{G}}=5 ~Ca$  and for $B_\mathcal{D}=5~Ca$.}
\label{fig2}
\end{figure}
Figure \ref{fig2b} displays the broader wavenumber dependence for the case $B_{\mathcal{G}}=B_{\mathcal{D}}=5Ca$. Starting from the long-wave limit, $Ma_c$ rises to a local maximum, then decreases to a minimum before increasing again at larger $k$, where capillarity and dissipative effects become important. The curves in Figure \ref{fig2a} also show that the influence of the electric field diminishes as the wavenumber increases: short-wavelength interfacial disturbances are comparatively insensitive to the imposed potential, whereas long-wavelength disturbances respond strongly to it.

To clarify the associated flow patterns, we examine the eigenfunctions at neutral stability and evaluate $(d w_1/d z)/h_1$ at the perturbed surface. For pure Marangoni instability, this ratio is positive, corresponding to downward flow away from an interfacial crest; by contrast, pure electrostatic instability has no perturbation flow at onset (Figures \ref{figflow}a and \ref{figflow}c). When both mechanisms act, the ratio is negative for $Ma_c<0$ and positive for $Ma_c>0$. As shall be discussed in Section \ref{nonlinear}, the subsequent nonlinear flow for $Ma>Ma_c$ follows the linear prediction when $Ma_c<0$, but reverses direction relative to the linear prediction when $Ma_c>0$. We now turn toward the results obtained from long-wave analysis.

\begin{table}
\centering
\begin{tabular}{l@{\hspace{2cm}}l}
\hline
\textbf{Dimensionless groups} & \textbf{Range} \\
\hline
$Re$ &  70-110\\
$Ca$ &  $1/Re$\\
$B_\mathcal{D}$ &  0-30$~Ca$\\
$Ma$ & 0-2\\
$Pr$ & 19-22\\
$B_\mathcal{G}$ & 0-30$~Ca$\\
$Bi$ & 0.04-0.14\\
\hline
\end{tabular}
\caption{Dimensionless groups based on the properties of DMSO. Here $Re\,Ca\approx 1$.}
\label{table_2}
\end{table}

\subsection{The Long-Wave Equations}\label{long_wave_eq}
\par We start with the nondimensionalized governing equations \eqref{eq2_9}-\eqref{ThetaCC}, which we truncate at $\mathcal{O}(\delta)$. Thus, inertia, enters at $\mathcal{O}(\delta)$ and is accounted for, while viscous and thermal diffusion in the horizontal direction enter at $\mathcal{O}(\delta^{2})$ and are neglected.\\ 
\indent We obtain the continuity equation
\begin{equation}\label{eq4_1}
     \frac{\partial u}{\partial x}+\frac{\partial w}{\partial z} = 0,
\end{equation}
the $x-$momentum equation
\begin{equation}\label{eq4_2}
\delta Re \left(\frac{\partial u}{\partial t}+ u\frac{\partial u}{\partial x} +w\frac{\partial u}{\partial z}\right) = -\delta \frac{\partial p}{\partial x} +\frac{\partial^2 u}{\partial z^2},
\end{equation}
and the $z-$momentum equation
\begin{equation}\label{eq4_3}
- \delta\: \frac{\partial p}{\partial z}-\delta\:\mathcal{G}=0,
\end{equation}
and the energy equation
\begin{equation}\label{eq4_4}
\delta \left(\frac{\partial T}{\partial t}+ u\frac{\partial T}{\partial x} +w\frac{\partial T}{\partial z}\right) =  \frac{\partial^2 T}{\partial z^2},
\end{equation}
where we have assumed $Re$ to be of $\mathcal{O}(1)$. In the dielectric phase we have 
\begin{equation}
\frac{\partial^{2} \psi}{\partial z^{2}}=0
\end{equation}
subject to $\psi=0$ at $z=\mathcal{H}$ and $\psi=1$ at $z=h(x,t)$. This is the leading-order reduction of the dielectric Laplace equation in the long-wave limit: horizontal derivatives of the potential are of higher order. The resulting leading-order potential is linear in $z$ at each horizontal position, with a local electric-field strength that depends on the instantaneous gap width,  $\mathcal{H}-h(x,t)$. Thus the full two-dimensional Laplace problem is used in the arbitrary-wavenumber linear analysis, whereas the nonlinear long-wave model uses its leading-order local-gap approximation.

\par The other conditions at $z=h(x,t)$ are
\begin{equation}\label{CCeps2}
    \delta\:\frac{\partial h}{\partial t}=-\delta\:u\frac{\partial h}{\partial x}+\delta\:w,
\end{equation}
\begin{equation}\label{CCeps21}
    \frac{\partial u}{\partial z} =-\delta\,  Ma \left(\frac{\partial T}{\partial x}+\frac{\partial T}{\partial z}\frac{\partial h}{\partial x}\right),
\end{equation}
\begin{equation}\label{CCeps22}
     -\delta\:p-\delta\, \mathcal{D}\left(\frac{\partial \psi}{\partial z}\right)^{2}=\frac{\delta^{3}}{Ca}\frac{\partial^{2} h}{\partial x^{2}},
\end{equation}
and
\begin{equation}\label{CCeps23}
    Bi (T-T_C) + \frac{\partial T}{\partial z}=0,
\end{equation}
where we have assumed the capillary number, $Ca$, to be at most of $\mathcal{O}(\delta^2)$, the Marangoni number, $Ma$, to be of $\mathcal{O}(1)$ and the dimensionless potential $\mathcal{D}$ to be of $\mathcal{O}(1)$. We designate the system of truncated equations given by \eqref{eq4_1}-\eqref{CCeps23} as the $(1+\delta)$ model.
 Next, we eliminate the pressure, $p$, from the $x-$momentum equation \eqref{eq4_2} via the $z-$momentum Equation \eqref{eq4_3} and the normal force balance Equation \eqref{CCeps22}. Integration of the $z-$momentum Equation \eqref{eq4_3} from $z$ to $z$=$h(x,t)$, and substitution of \eqref{CCeps22} for $\left.{p}\right|_{h}$ yields the pressure profile in the liquid film, i.e.,
\begin{equation} \label{eq4_7}
   \delta \:p\vert_{z}=-\delta\, \mathcal{D}\left(\frac{\partial \psi}{\partial z}\right)^{2}-\frac{\delta^{3}}{Ca}\frac{\partial^{2} h}{\partial x^{2}}+\delta\,\:\mathcal{G}(h-z),
\end{equation}
which is then substituted into the $x-$momentum Equation \eqref{eq4_2}. As a result, we obtain the so-called boundary layer equation governing momentum transport within the liquid film in the long-wave limit, which replaces Equation \eqref{eq4_2} by 
\begin{equation}\label{eq4_8}
\begin{split}
     \delta\:Re\: \left(\frac{\partial u}{\partial t}+u \frac{\partial u}{\partial x}+w \frac{\partial u}{\partial z}\right) = \delta\, \mathcal{D}\frac{\partial }{\partial x}\left(\frac{\partial \psi}{\partial z}\right)^{2}+\frac{\delta^{3}}{Ca}\frac{\partial^{3} h}{\partial x^{3}}-\delta\:\mathcal{G}\: \frac{\partial h}{\partial x}+\frac{\partial^{2} u}{\partial z^{2}}.
    \end{split}
\end{equation}
These truncated equations lead to the Weighted Residual Boundary Layer (WRIBL) model which is described in detail in Appendix \ref{The WRIBL model} and which is used to analyze the interfacial dynamics.  This step is preceded by considering the linearized form of the long-wave equations to show the region of agreement in wave number with the arbitrary wave model. The purpose of repeating the linear calculation with the WRIBL equations is not to introduce a second, independent prediction of the onset threshold. The arbitrary-wavenumber calculation above provides the reference neutral curve without invoking the long-wave truncation, whereas the WRIBL calculation tests the range of wavenumbers over which that reduced model reproduces the reference threshold. This comparison identifies the long-wave region in which the subsequent nonlinear WRIBL simulations are appropriate. Agreement of neutral curves is a necessary consistency check at onset.

\subsection{Linear stability from the WRIBL Equations}\label{WRIBL_linear}
\begin{figure}
  \centering
 \includegraphics[width=12cm]{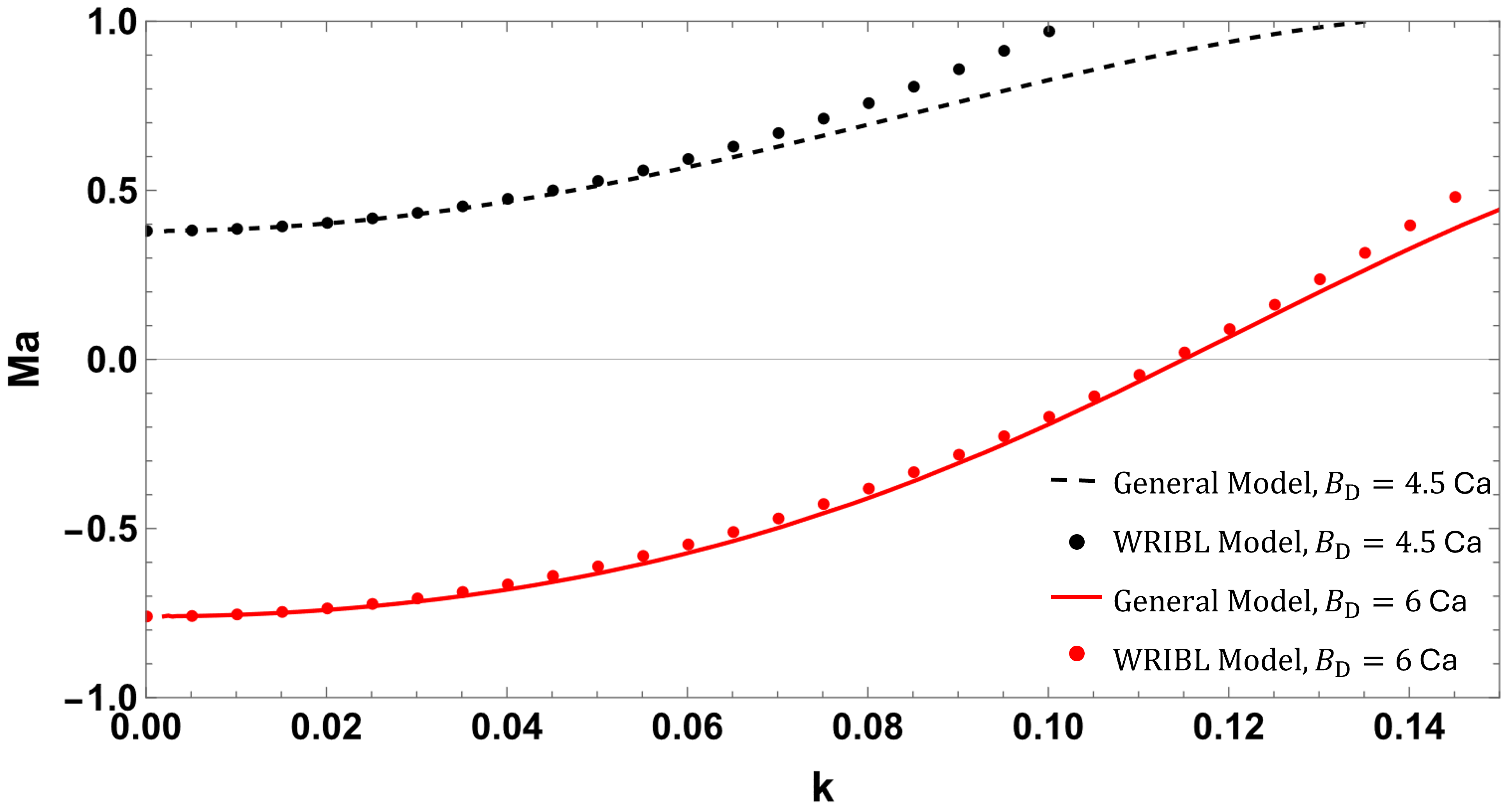}
  \caption{$Ma$ versus k curves ($k_{arbitrary}\equiv\delta k_{longwave}$) obtained from the WRIBL model in the presence of electrostatic instability for $B_\mathcal{D}=4.5~Ca$ (black circles), and $6~Ca$ (red circles) for $\delta=0.1$. The results obtained from the arbitrary wave model are given by the dashed and solid curves.}
  \label{fig5up}
\end{figure}

 The governing equations \eqref{eqWRIBL}-\eqref{eq4_40} represent the $1+\delta$ WRIBL model. Following a similar approach as in section \ref{any_wave} and linearizing the WRIBL governing equations \eqref{eq4_26}, \eqref{eq4_27}, and \eqref{eq4_40}, yields an expression for the critical Marangoni number for an assigned potential, i.e.,
\begin{equation} \label{simple Mac}
    Ma_c=\frac{\left[2 (Bi+1) (\mathcal{H}^3 \left(B_{\mathcal{G}}+k^2 \delta^2\right)-B_ {\mathcal{D}})\right]}{3 Ca \mathcal{H}^3}
\end{equation}
A comparison of $Ma_c$ versus $k$ curves (note that $k_{arbitrary}\equiv\delta k_{longwave}$) obtained from the arbitrary wave (curves) and long-wave (circles) models is shown in Figure \ref{fig5up}, where we can see the agreement is good for low $k$. The agreement at small $k$, illustrated here for $\delta=0.1$, provides the basis for restricting the nonlinear calculations to long-wave disturbances. The comparison should not be extrapolated to the short-wave minimum, where the long-wave approximation is not expected to remain accurate. For a finite periodic width, the chosen fundamental mode $k_1=2\pi/W$ must also fall within this agreement region. Also note that the low wavenumber region (Figure~\ref{fig5up}) reveals a crossover point where $Ma_c$ becomes negative when $B_\mathcal{D}$ is large enough.

The interface evolution upon instability can be determined via nonlinear calculations using the general WRIBL model described in Appendix \ref{The WRIBL model}, which we turn to in the next section. We shall show in that section that inertia, at the very least, has a quantitative effect on the results. A conventional lubrication model slaves the flux to the instantaneous film shape. Here, the weighted-residual model instead evolves the flux and interfacial temperature together with the film thickness, allowing the retained inertial and convective-thermal contributions to affect the transient evolution.

\section{Nonlinear evolution of the surface using the WRIBL model}\label{nonlinear}

We examine the nonlinear evolution of the liquid--dielectric interface using the WRIBL equations derived in Appendix~\ref{The WRIBL model}. The aim is to determine how thermocapillary and electrostatic stresses, acting separately or together, affect the evolution toward film thinning or pillar formation.

The computations are performed on a periodic domain of width $W=2\pi/k$, corresponding to one wavelength of the imposed disturbance. Unless otherwise specified, the initial conditions are $h(x,0)=0+0.05\cos(kx)$, $q(x,0)=0$, and $\theta(x,0)=0$. The WRIBL equations in Appendix~\ref{The WRIBL model} are solved using Fourier spectral collocation \citep{guo2012application}. We use 150 collocation points, having checked convergence with 180, 200, and 250 points. Time integration uses the adaptive \texttt{NDSolve} routines in \textit{Mathematica} version 14.2\textregistered.

To assess the importance of inertia, we also examined pure Marangoni instability without gravity or applied electric potential ($B_\mathcal{G}=B_\mathcal{D}=0~Ca$). The dimensional velocity extracted from this nonlinear solution yields a flow-based Reynolds number of approximately 80, close to the representative $Re=70$ used in the computations. This supports retaining inertial contributions in the WRIBL model. In the following discussion of the calculations, we assume hereafter that $Re=70$, $Ca=1/Re$,  $Pr=22.2$, and $\delta=0.1$ unless explicitly stated otherwise.

\subsection{Marangoni instability and electrostatic compensation of gravity}

\begin{figure}
  \centering
  \includegraphics[width=10cm]{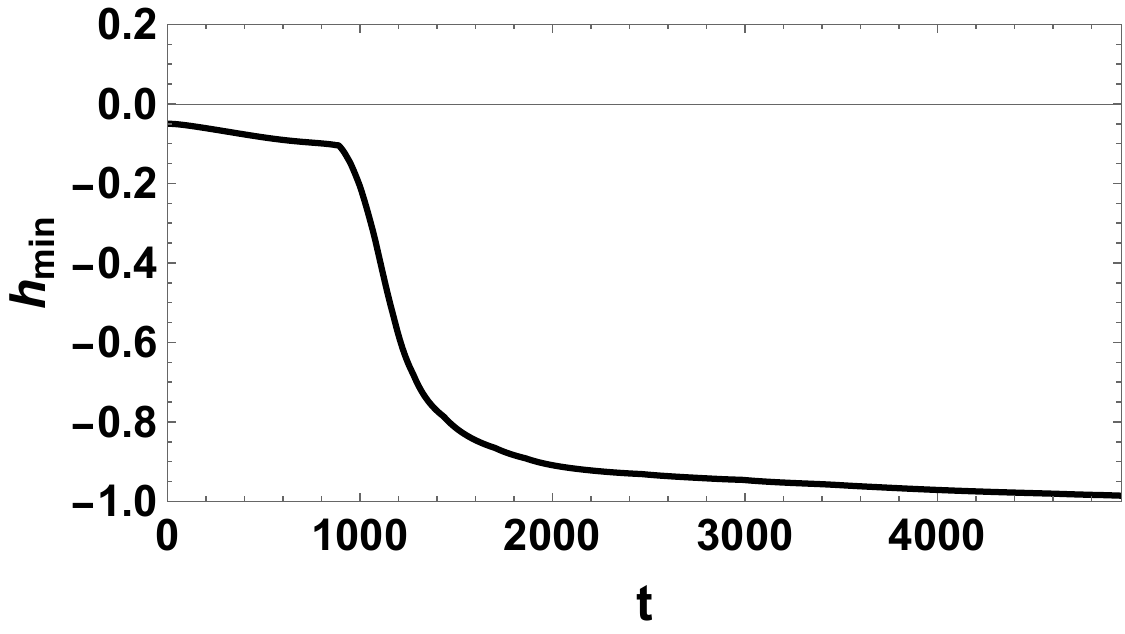}
  \caption{$h_{min}$ versus time for the pure Marangoni case. The following are the values of the dimensionless groups used in the plot: $Re=70$, $Ca=1/Re$, $\mathcal{H}=3$, $Bi=0.04$, $Pr=22.4$, $Ma=0.6$,  and $\delta=0.1$.}
  \label{hminvst1}
\end{figure}

\begin{figure}
  \centering
  \includegraphics[width=13cm]{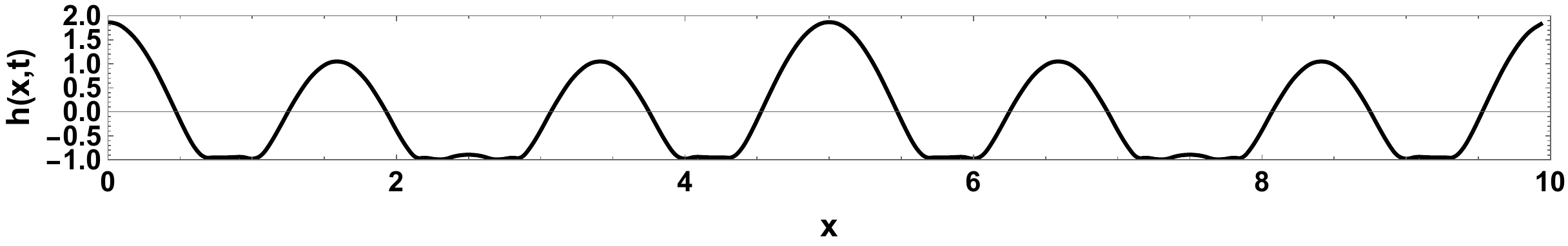}
  \caption{The nonlinear evolution of the surface for the case of Marangoni instability in the absence of gravity and electrostatic potential. The dimensionless groups in the nonlinear simulations are given in Figure \ref{hminvst1}.}
  \label{hvsx1}
\end{figure}

For pure Marangoni instability without gravity or electric potential, we take $\mathcal{H}=3$, $Bi=0.04$ and $Ma=0.6$. The minimum film thickness decreases with time (figure~\ref{hminvst1}), and the surface profiles show a descending trough that buckles to form two neighboring crests (cf. figure~\ref{hvsx1}; Movie 1). The film subsequently approaches a localized dry spot at the lower wall. Similar buckling behavior was observed by \citet{boos1999cascade}.

\begin{figure}
  \centering
  \includegraphics[width=8cm]{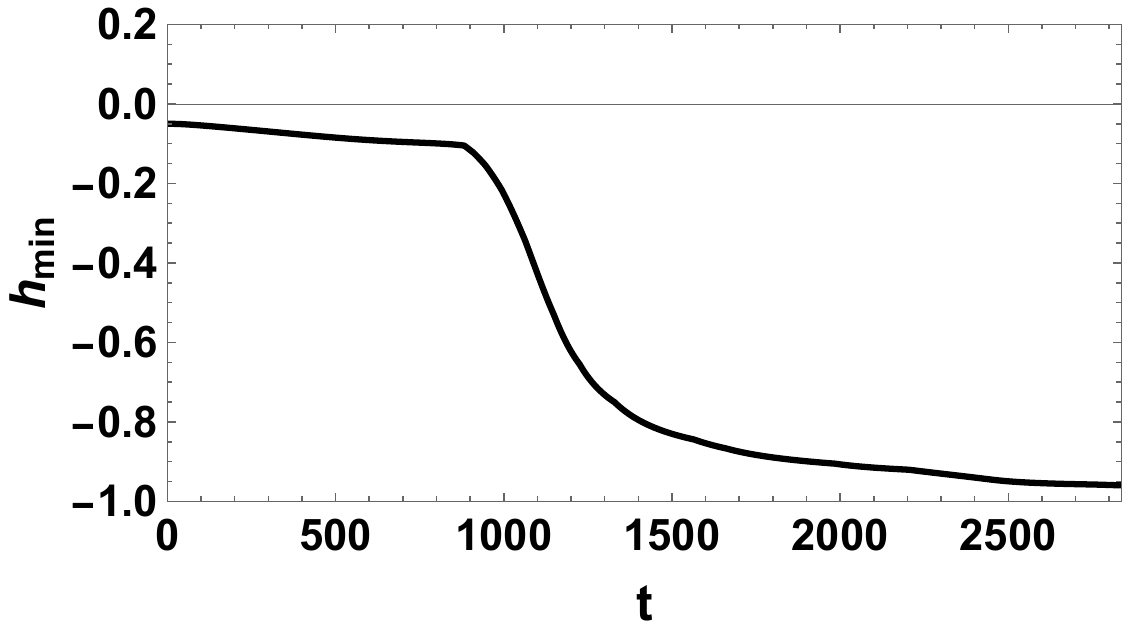}
  \caption{$h_{min}$ versus time for the case where gravity and electrostatic potential counteract in the presence of Marangoni instability. The following are the values of the dimensionless groups used in the plot: $Re=70$, $Ca=1/Re$, $B_\mathcal{G}=0.03~Ca$, $B_\mathcal{D}=1~Ca$, $\mathcal{H}=3$, $Bi=0.04$, $Pr=22.4$, $Ma=0.6$, and $\delta=0.1$.}
  \label{hminvst2}
\end{figure}

\begin{figure}
  \centering
  \includegraphics[width=13.5cm]{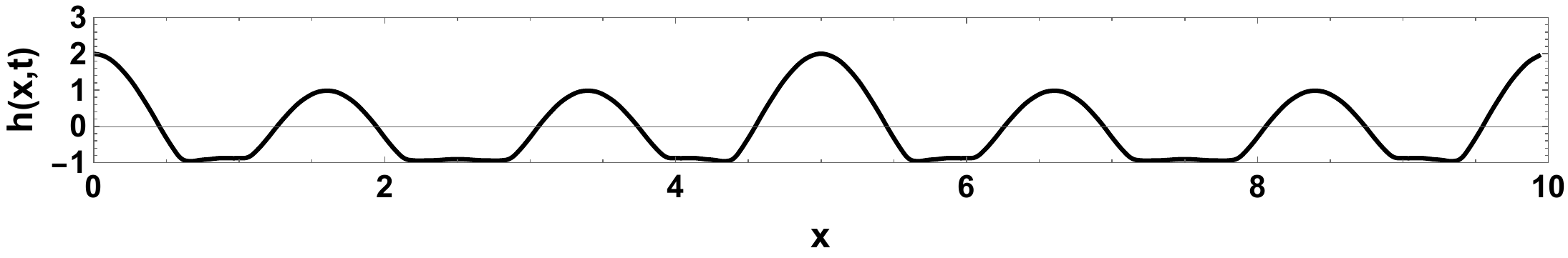}
  \caption{The nonlinear evolution of the surface for the case of Marangoni instability where gravity and electrostatic potential counteract each other in the presence of Marangoni instability. The dimensionless groups in the nonlinear simulations are given in Figure \ref{hminvst2}.}
  \label{hvsx2}
\end{figure}

We next compare this evolution with a case in which gravity and the applied electrostatic potential oppose one another. The long-wave neutral stability condition suggests the approximate balance $B_{\mathcal{G}}\simeq B_{\mathcal{D}}/\mathcal{H}^{3}$ (equation~\ref{eqpot2}). For the second calculation, the parameters used are as before, except we now have $B_{\mathcal{G}}=0.03\,Ca$ and $B_{\mathcal{D}}=1\,Ca$, values that cause electrical potential to counter balance gravity. Figures~\ref{hminvst2} and \ref{hvsx2} (cf. Movie 2)show that the surface again develops a buckling trough and approaches dry-out. The similarity to the pure Marangoni case suggests that electric forcing can emulate selected aspects of reduced-gravity interfacial evolution, although cancellation in the linear neutral condition does not imply exact nonlinear dynamical equivalence.

\subsection{Pure electrostatic instability}

\begin{figure}
  \centering
  \includegraphics[width=10cm]{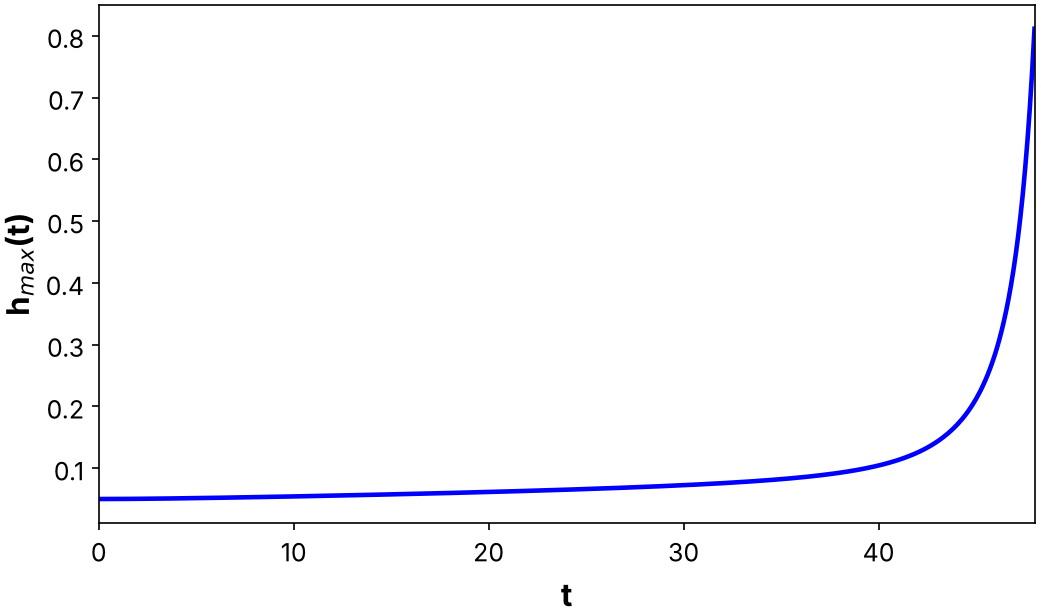}
  \caption{$h_{max}$ versus time for the electrostatic instability. The following are the values of the dimensionless groups used in the plot: $Re=70$, $Ca=1/Re$, $\mathcal{H}=1$, $Bi=0.14$, $Pr=22.4$, $Ma=0$, and $\delta=0.1$.}
  \label{hmaxvst_electro}
\end{figure}

For pure electrostatic instability, we set $Ma=0$, $Bi=0$, $B_{\mathcal{G}}=0$, $B_{\mathcal{D}}=6\,Ca$, and $\mathcal{H}=1$. The Maxwell stress drives the crest toward the upper electrode, while the trough recedes but remains separated from the lower wall during the computed evolution (cf. Movie 3). Figure~\ref{hmaxvst_electro} shows the rapid increase of the maximum film thickness as the crest approaches the upper electrode in finite time. This differs from the progressive thinning observed under pure Marangoni forcing. 

The gravity-countering effect of an electrostatic force suggests that a post-onset electrostatic instability is reminiscent of Rayleigh-Taylor instability. While there is apparent similarity in the linear stability regime at low wavenumber, the nonlinear evolution behavior of these two instabilities is substantially different  from one another (cf. Appendix \ref{appendixc}).

\subsection{Combined Marangoni and electrostatic instabilities}

We now consider the combined action of thermocapillary and electrostatic stresses. The linear stability results in figure~\ref{fig5up} identify a cutoff wavenumber as $k_{\mathrm{cutoff}}\approx0.115$, where the critical Marangoni number vanishes. The sign of $Ma_c$ indicates the balance of the two destabilizing mechanisms at onset, but does not by itself determine whether the nonlinear surface forms a pillar or approaches a dry spot.

\begin{figure}
\centering
\includegraphics[width=12cm]{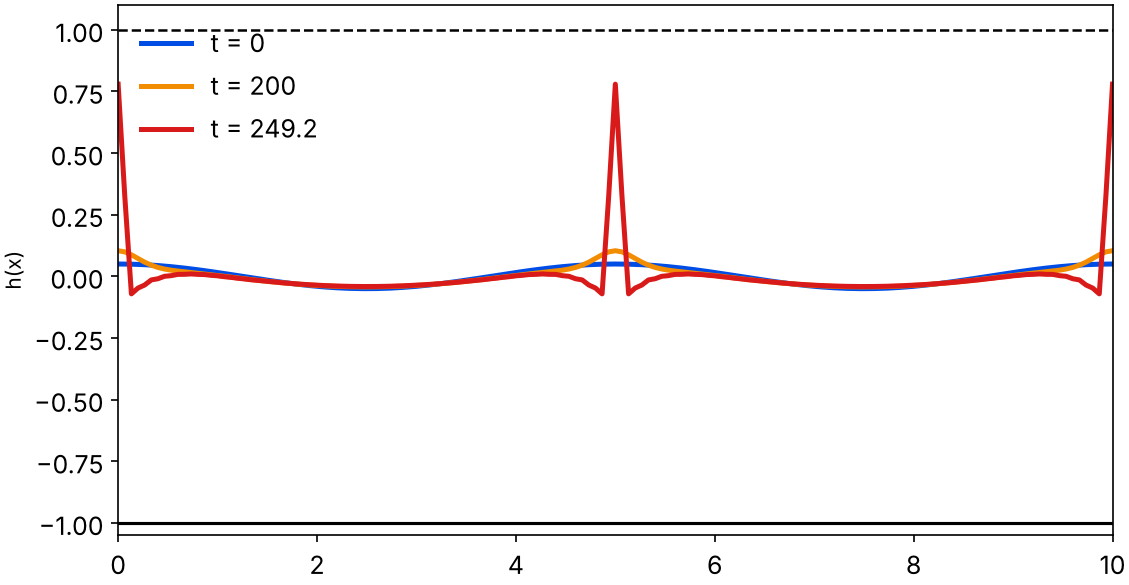}
\caption{Nonlinear evolution of the surface is shown for the case of $Re=70$, $Ca=1/Re$, $B_\mathcal{G}=6~Ca$, $B_\mathcal{D}=6~Ca$, $\mathcal{H}=1$, $Bi=0.14$, $Pr=22.4$, $Ma=-0.3$, and $\delta=0.1$.}
\label{fig3a}
\end{figure}

\begin{figure}
\centering
    \includegraphics[width=13.5cm]{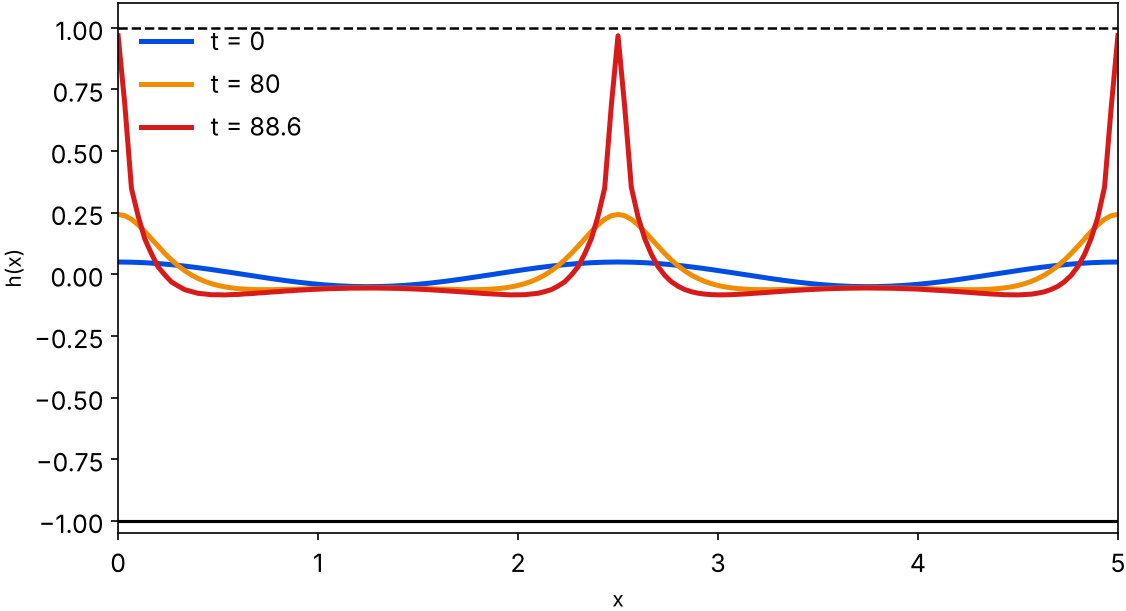}
\caption{Nonlinear evolution of the surface is shown for the case of $Re=70$, $Ca=1/Re$, $B_\mathcal{G}=6~Ca$, $B_\mathcal{D}=6~Ca$, $\mathcal{H}=1$, $Bi=0.14$, $Pr=22.4$, $Ma=0.06$, and $\delta=0.2$.}
\label{fig3b}
\end{figure}

For the negative-Marangoni-number example in Figure~\ref{fig3a}, $Ma\approx-0.3$, the latter is approximately $40\%$ above the reported critical value at $k=0.06$ of Figure \ref{fig5up}. Maxwell stresses pull the interface upward into pillars (cf. Movie 4), and the flow direction agrees with the linear-stability prediction. For the positive-Marangoni-number example in Figure~\ref{fig3b},  $Ma=0.2$, approximately $10\%$ above the reported critical value at $k\approx0.12$ of Figure \ref{fig5up}. The electric forcing again produces pillar formation (cf. Movie 5), with flow directed toward the growing crests.

\begin{figure}
  \centering
 \includegraphics[width=13.5cm]{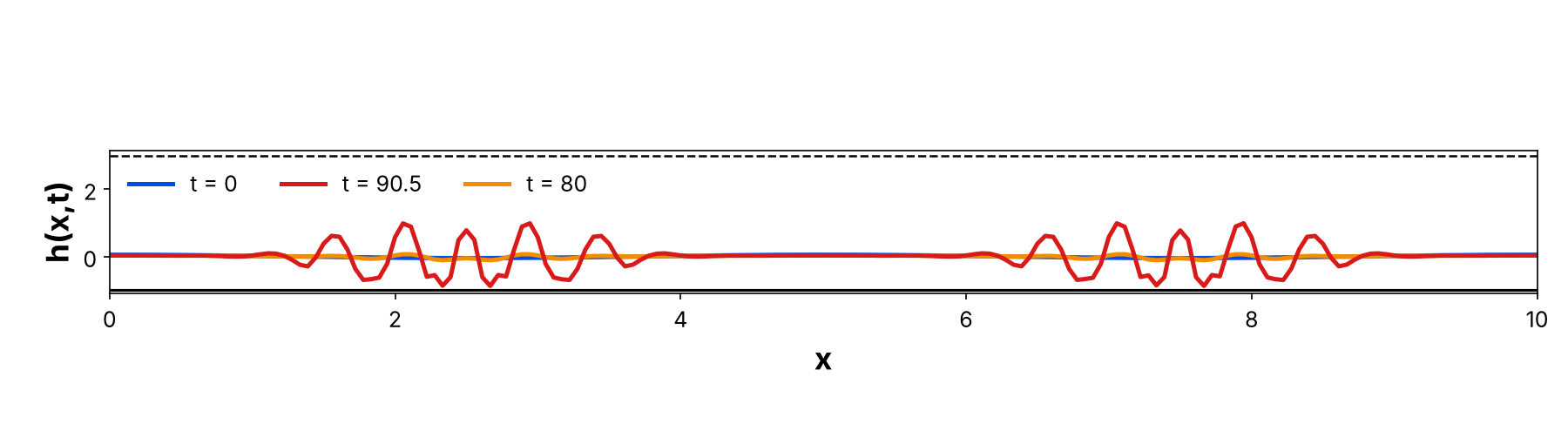}
\caption{Nonlinear evolution of the interface is shown for the case of $Re=70$, $Ca=1/Re$, $B_\mathcal{G}=6~Ca$, $B_\mathcal{D}=6~Ca$, $\mathcal{H}=3$, $Bi=0.04$, $Pr=22.4$, $Ma=5$, and $\delta=0.1$.}
  \label{figdryspot}
\end{figure}

When the dielectric layer is thicker, the nonlinear outcome changes. In the case shown in Figure~\ref{figdryspot} (cf. Movie 6), the surface initially rises under electrostatic forcing, but the larger distance to the upper electrode prevents a pillar from bridging the gap before the adjacent trough becomes very thin. The evolution therefore tends toward dry-out rather than electrode contact. This competition depends on the geometry as well as the imposed forcing, i.e., the maximum film height and minimum film thickness must be considered together.

In short, the calculations show that pillar formation can occur for negative Marangoni numbers and persist for positive values when the dielectric layer is relatively thin. With a thicker dielectric layer, progressive thinning may instead dominate. The \textit{Mathematica}\textregistered~ code used for the linear stability and nonlinear calculations is supplied in the supplementary material.

\section{Summary}
 We have investigated the combined effects of thermocapillary and electrostatic stresses on the linear stability and nonlinear evolution of the surface between a conducting liquid and an overlying dielectric but hydrodynamically passive fluid. The linear stability analysis demonstrates that an applied DC electric field can counteract the stabilizing influence of gravity, particularly for long-wavelength disturbances, thereby reducing the critical Marangoni number. At sufficiently large applied potentials, instability can occur even in the absence of destabilizing thermal forcing. An important result is that appropriately chosen electrostatic potentials can reproduce aspects of the nonlinear interfacial evolution associated with thermocapillary instability under reduced gravity. 

The nonlinear calculations, performed with a WRIBL scheme that takes inertia into account,  reveal two distinct mechanisms of interfacial evolution. Thermocapillary forcing promotes localized film thinning and eventual dryout, which is approached only asymptotically in infinite time in the absence of van der Waals forces. In contrast, electrostatic forcing promotes the formation of pillars that grow toward the upper electrode. Because the overlying dielectric fluid is treated as passive, these pillars can reach the upper wall in finite time. Under combined forcing, the competition between thermocapillary and electrostatic stresses determines whether pillaring or film thinning dominates. The relative thicknesses of the conducting and dielectric layers play an important role in determining the outcome.

These findings demonstrate that electrostatic forcing not only modifies the onset of thermocapillary instability but also influences its subsequent nonlinear development. More importantly, they establish a physical basis for using DC electric fields to emulate selected reduced-gravity interfacial phenomena in terrestrial experiments. Although electrostatic forcing cannot reproduce every aspect of reduced gravity, it provides a controllable means of investigating interfacial instabilities relevant to transport phenomena in space.

\section*{Acknowledgments}
The authors gratefully acknowledge partial funding from  NSF 2422919 and NASA grant 80NSSC23K0457. We also acknowledge funding from Anusandhan National Research Foundation via the  Prime Minister Early Career Research Grant (PMECRG) scheme (ANRF/ECRG/2024/001265/ENS) and the International Travel Support scheme ANRF ITS/2024/005066.
\section*{Declaration of Interests}
The authors report no conflict of interest.
\appendix
\section{Linear stability analysis: Derivation}\label{appendixa}
Under neutral conditions, the linearized Navier-Stokes equations and energy equation are given by
\begin{equation}
ik\:u_{1}+\frac{\partial w_{1}}{\partial z}=0,
\end{equation}

\begin{equation}
-ikp_{1} -k^{2}u_{1} +\frac{d^2 u_{1}}{d z^2}=0,
\end{equation}

\begin{equation}
-\frac{\partial p}{\partial z} -k^{2} w_{1} +\frac{d^2 w}{d z^2}=0,
\end{equation}
and
\begin{equation}
Re\, Pr\, \left(w_{1}\frac{\partial T_{0}}{\partial z}\right) = -k^{2}T_{1} +\frac{d^2 T_{1}}{d z^2}.
\end{equation}
We now eliminate pressure from the momentum equations by first taking the derivative of the $x$-momentum equation with respect to $z$. Second, the derivative of the $z$-momentum equation with respect to $x$ is taken. We then take the $x$-derivative of the resulting equation and employ the continuity equation. This yields,
\begin{equation}
    \nabla^{4}w_{1}=0.
\end{equation}
The analytical solutions for the $z$-component velocity and temperature can be obtained as follows
\begin{align}
w &= c_1 e^{kz} + c_2 e^{-kz} + c_3\, z\, e^{kz} + c_4\, z\, e^{-kz}, \\[4pt]
\mbox{and}\:\:\:
T &= c_5 e^{kz} + c_6 e^{-kz}
   - \frac{\Pr\,\mathrm{Re}}{8k^{3}}\, e^{-kz}
   \Big( -c_4 + c_3 e^{2kz} - 2 c_2 k - 2 c_1 e^{2kz} k \notag \\
   &\qquad - 2 c_4 k z - 2 c_3 e^{2kz} k z - 4 c_2 k^{2} z + 4 c_1 e^{2kz} k^{2} z
          - 2 c_4 k^{2} z^{2} + 2 c_3 e^{2kz} k^{2} z^{2} \Big).
\end{align}

The corresponding linearized boundary conditions for the perturbed $z$-component velocity and temperature are 
\begin{align}
\quad & w_{1} \big|_{z=0} = 0, \\[2pt]
\quad & \left( -\frac{\partial^{2} w_{1}}{\partial z^{2}} - k^{2} w_{1} \right)\!\bigg|_{z=0}
   = -\mathrm{Ma}\left( -k^{2} T_{1} + k^{2} h_{1} \right)\!\Big|_{z=0}, \\[2pt]
\quad & \mathrm{Bi}\,(T_{1} - h_{1})\big|_{z=0} = -\frac{\partial T_{1}}{\partial z}\bigg|_{z=0}, \\[2pt]
\quad & T_{1} \big|_{z=-1} = 0, \\[2pt]
\quad & w_{1} \big|_{z=-1} = 0, \\[2pt]
\mbox{and}\:\:\:\:
\quad & \frac{\partial w_{1}}{\partial z}\bigg|_{z=-1} = 0.
\end{align}
Upon solving the above governing equations along with the boundary conditions, we get,
\begin{equation}
\begin{split}
    c_{1}=-8 h_{1} e^{2 k} \left(e^{2 k}+1\right) k^4 Ma\big/\Big[32 Bi e^{2 k} k^2-32 Bi e^{4 k} k^2-8 Bi e^{2 k} k-8 Bi e^{4 k} k\\+8 Bi e^{6 k} k+8 Bi k+4 e^{2 k} k^3 Ma Pr Re+4 e^{4 k} k^3 Ma Pr Re-32 e^{2 k} k^3-32 e^{4 k} k^3\\-8 e^{2 k} k^2+8 e^{4 k} k^2+8 e^{6 k} k^2-8 k^2-3 e^{2 k} Ma Pr Re+3 e^{4 k} Ma Pr Re\\-e^{6 k} Ma Pr Re+Ma Pr Re\Big],
\end{split}
\end{equation}

\begin{equation}
    \begin{split}
        c_{2}=8 h_{1} e^{2 k} \left(e^{2 k}+1\right) k^4 Ma\big/\Big[32 Bi e^{2 k} k^2-32 Bi e^{4 k} k^2-8 Bi e^{2 k} k-8 Bi e^{4 k} k\\+8 Bi e^{6 k} k+8 Bi k+4 e^{2 k} k^3 Ma Pr Re+4 e^{4 k} k^3 Ma Pr Re-32 e^{2 k} k^3-32 e^{4 k} k^3\\-8 e^{2 k} k^2+8 e^{4 k} k^2+8 e^{6 k} k^2-8 k^2-3 e^{2 k} Ma Pr Re+3 e^{4 k} Ma Pr Re\\-e^{6 k} Ma Pr Re+Ma Pr Re\Big],
    \end{split}
\end{equation}

\begin{equation}
    \begin{split}
        c_{3}=4 h_{1} e^{2 k} \left(e^{2 k}+1\right) \left(-2 k+e^{2 k}-1\right) k^3 Ma\big/\Big[32 Bi e^{2 k} k^2-32 Bi e^{4 k} k^2\\-8 Bi e^{2 k} k-8 Bi e^{4 k} k+8 Bi e^{6 k} k+8 Bi k+4 e^{2 k} k^3 Ma Pr Re+4 e^{4 k} k^3 Ma Pr Re\\-32 e^{2 k} k^3-32 e^{4 k} k^3-8 e^{2 k} k^2+8 e^{4 k} k^2+8 e^{6 k} k^2-8 k^2\\-3 e^{2 k} Ma Pr Re+3 e^{4 k} Ma Pr Re-e^{6 k} Ma Pr Re+Ma Pr Re\Big],
    \end{split}
\end{equation}

\begin{equation}
    \begin{split}
        c_{4}=4 h_{1} \left(e^{2 k}+1\right) k^3 \left(2 e^{2 k} k-e^{2 k}+1\right) Ma\big/\Big[32 Bi e^{2 k} k^2-32 Bi e^{4 k} k^2\\-8 Bi e^{2 k} k-8 Bi e^{4 k} k+8 Bi e^{6 k} k+8 Bi k+4 e^{2 k} k^3 Ma Pr Re+4 e^{4 k} k^3 Ma Pr Re\\-32 e^{2 k} k^3-32 e^{4 k} k^3-8 e^{2 k} k^2+8 e^{4 k} k^2+8 e^{6 k} k^2-8 k^2\\-3 e^{2 k} Ma Pr Re+3 e^{4 k} Ma Pr Re-e^{6 k} Ma Pr Re+Ma Pr Re\Big],
    \end{split}
\end{equation}

\begin{equation}
    \begin{split}
        c_{5}=h_{1} e^{2 k} (-64 Bi e^{2 k} k^2+16 Bi e^{4 k} k-16 Bi k+4 e^{2 k} k^3 Ma Pr Re+4 k^3 Ma Pr Re\\-4 e^{2 k} k^2 Ma Pr Re-4 k^2 Ma Pr Re-2 e^{2 k} k Ma Pr Re-2 k Ma Pr Re\\+4 e^{2 k} Ma Pr Re-e^{4 k} Ma Pr Re-3 Ma Pr Re)\big/2 \Big[32 Bi e^{2 k} k^2-32 Bi e^{4 k} k^2\\-8 Bi e^{2 k} k-8 Bi e^{4 k} k+8 Bi e^{6 k} k+8 Bi k+4 e^{2 k} k^3 Ma Pr Re+4 e^{4 k} k^3 Ma Pr Re\\-32 e^{2 k} k^3-32 e^{4 k} k^3-8 e^{2 k} k^2+8 e^{4 k} k^2+8 e^{6 k} k^2-8 k^2-3 e^{2 k} Ma Pr Re\\+3 e^{4 k} Ma Pr Re-e^{6 k} Ma Pr Re+Ma Pr Re\Big],
    \end{split}
\end{equation}
and
\begin{equation}
    \begin{split}
    c_{6}=h_{1} (64 Bi e^{2 k} k^2-16 Bi e^{4 k} k+16 Bi k+4 e^{2 k} k^3 Ma Pr Re+4 e^{4 k} k^3 Ma Pr Re\\+4 e^{2 k} k^2 Ma Pr Re+4 e^{4 k} k^2 Ma Pr Re-2 e^{2 k} k Ma Pr Re-2 e^{4 k} k Ma Pr Re\\-4 e^{2 k} Ma Pr Re+3 e^{4 k} Ma Pr Re+Ma Pr Re)\big/2 \Big[32 Bi e^{2 k} k^2-32 Bi e^{4 k} k^2\\-8 Bi e^{2 k} k-8 Bi e^{4 k} k+8 Bi e^{6 k} k+8 Bi k+4 e^{2 k} k^3 Ma Pr Re+4 e^{4 k} k^3 Ma Pr Re\\-32 e^{2 k} k^3-32 e^{4 k} k^3-8 e^{2 k} k^2+8 e^{4 k} k^2+8 e^{6 k} k^2-8 k^2-3 e^{2 k} Ma Pr Re\\+3 e^{4 k} Ma Pr Re-e^{6 k} Ma Pr Re+Ma Pr Re\Big].
    \end{split}
\end{equation}
The perturbed potential is governed by 
\begin{equation}
    \nabla^{2} \psi_{1}=0.
\end{equation}
The solution for the above equation is given by
\begin{equation}
    \psi_{1}=c_{7}e^{kz}+c_{8}e^{-kz}.
\end{equation}
The corresponding boundary conditions for the perturbed potential are as follows, 
\begin{equation}
    \left(\psi_{1}+\frac{d \psi_{0}}{d z}h_{1}=0\right)\bigg|_{z=0}\,\,\mbox{and}\,\,\psi_{1}\big|_{z=\mathcal{H}}=0.
\end{equation}
Upon solving the above equations for the perturbed potential, we get
\begin{equation}
    \psi_{1} = \frac{h_{1}}{\mathcal{H}}\left[-\coth (k\,\mathcal{H})\sinh(k\,z)+\cosh(k\,z)\right].
\end{equation}

\section{The WRIBL model}\label{The WRIBL model}
As we are concerned with the region where dry-out can occur under Marangoni instability, we focus on the long-wave mode, for which $\delta{\ll}1$, and derive a low-dimensional model, the Weighted Residual Integral Boundary Layer (WRIBL) model \citep{kalliadasis2011falling}. These models are used where inertial effects ought not to be ignored \citep{kalliadasis2011falling,cellier2020new,wray2017accurate,rohlfs2021effect,wray2022electrostatic,dinesh2022thinfilm,goel2023reduced,dinesh2024effect,ignatius2024influence}.
The retention of inertia in the WRIBL formulation is motivated not only by the reference Reynolds number used in the governing equations but also by the flow speeds obtained from the nonlinear calculations. As documented in the subsection titled ``Nonlinear evolution of the surface using the WRIBL model,'' a pure Marangoni calculation using the physical properties listed in the Tables \ref{table_1} and \ref{table_2}, yields a Reynolds number of approximately 80 when evaluated using the actual dimensional flow velocity (in SI units, m/s) extracted from the nonlinear solution. Thus a posteriori estimate provides a physical motivation for retaining inertial effects.

\par We reduce the dimension of the system of governing equations \eqref{eq4_1}-\eqref{eq4_8} by integrating the equations in the $z$-direction and describing the dynamics in terms of the surface deflection $h(x,t)$, flow rate $q(x,t)=\int_{-1}^{h(x,t)} u \:dz$, and surface temperature, $\theta(x,t)$.

\indent To achieve this, we first decompose the dependent variables, $u$ and $T$, into a leading-order contribution (highlighted by a hat) and an $\mathcal{O}(\delta)$ correction (highlighted by a tilde), i.e., 
\begin{equation}
    u(x,z,t)=\underbrace{\widehat{u}(x,z,t)}_{\mathcal{O}(1)}+\underbrace{\widetilde{u}(x,z,t)}_{\mathcal{O}(\delta)}
\end{equation}
and
\begin{equation}\label{eq4_10}
    T(x,z,t)=\underbrace{\widehat{T}(x,z,t)}_{\mathcal{O}(1)}+\underbrace{\widetilde{T}(x,z,t)}_{\mathcal{O}(\delta)},
\end{equation}
whence $\widehat{w}$ follows from equation \eqref{eq4_1}. The ordering should be read in conjunction with the explicit factors of $\delta$ in the displayed equations. In particular, with $Ma=\mathcal{O}(1)$ the tangential thermocapillary stress in \eqref{CCeps21} enters at order $\delta$, although it is retained in the trial velocity profile used below. The $\delta Ma$ contribution to that profile must not be interpreted as an order-one thermocapillary term. Retaining it in the trial function is a convenient way to impose the interfacial shear condition through the order used in the reduced model. The capillary contribution is retained with $Ca=\mathcal{O}(\delta^2)$ so that $\delta^3/Ca$ can enter at order $\delta$.

\par We require $\widehat{u}$ and $\widehat{T}$ to satisfy the governing equations \eqref{eq4_1}-\eqref{CCeps23} truncated at $\mathcal{O}(1)$ and by introducing appropriate functional forms. In particular, $\widehat{u}$ is governed by 

\begin{equation}\label{eq4_13}
\begin{split}
\frac{\partial^{2}\widehat{u}}{\partial z^{2}}=K,\:\:\:\:
\widehat{u}\big\vert_{z=-1}=0,\:\:\mbox{and}\:\:\frac{\partial \widehat{u}}{\partial z}\bigg\vert_{z=h(x,t)}=-\delta \: Ma \left(\frac{\partial \widehat{T}}{\partial x}\Big\vert_{z=h(x,t)}+\frac{\partial \widehat{T}}{\partial z}\Big\vert_{z=h(x,t)}\frac{\partial h}{\partial x}\right),
\end{split}
\end{equation}
Solving for $\widehat{u}$ in terms of $q(x,t)$ and $h(x,t)$, yields 
\begin{equation}\label{eq4_14}
\widehat{u}=-\frac{3 q (z+1-2 (h+1))(z+1)}{2 (h+1)^3}-\delta \:Ma  \frac{\partial\widehat{T}}{\partial x}\Big\vert_{z=h(x,t)} \frac{(z+1) (3(z+1)-2 (h+1))}{4 (h+1)},
\end{equation}
Similarly, $\widehat{T}$ is governed by, 
\begin{equation}\label{eq4_18}
\frac{\partial^{2} \widehat{T}}{\partial z^{2}}=0,\:\: \widehat{T}\big\vert_{z=-1}=1\:\:\mbox{and}\:\:\widehat{T}\big\vert_{z=h(x,t)}=\theta,
\end{equation}
where $\theta(x,t)$ is the temperature of the film free surface. Solving for $\widehat{T}$, we obtain
\begin{equation}\label{eq4_19}
\widehat{T}=\frac{ (\theta-1)}{h+1}(z+1)+1,
\end{equation}
which implies from equations \eqref{eq4_19} and \eqref{eq4_10} that the temperature correction, $\widetilde{T}$ satisfies,

\begin{equation}\label{eq4_20}
\widetilde{T}\big\vert_{z=-1}=0,\:\:\widetilde{T}\big\vert_{z=h}=0
\:\:\mbox{and}\:\:\frac{\partial \widetilde{T}}{\partial z}\bigg\vert_{z=h}=-\frac{h+\theta }{h+1}-Bi\, \theta
\end{equation}

Next, we introduce \eqref{eq4_14} and \eqref{eq4_19} into \eqref{eq4_8} and \eqref{eq4_4}, truncate the resulting equations at $\mathcal{O}(\delta)$, multiply with the weight functions $F(x,z,t)$ and $\mathcal{W}(x,z,t)$, and integrate over the film height. This yields the integral momentum equation
\begin{subequations}
\begin{equation}\label{eq4_11}
\begin{split}
    \int_{-1}^{h} \delta\, Re \left(\frac{\partial \widehat{u}}{\partial t}+\widehat{u} \frac{\partial \widehat{u}}{\partial x}+\widehat{w} \frac{\partial \widehat{u}}{\partial z}\right) F\,dz=
    \boxed{ \int_{-1}^{h} \frac{\partial^{2} (\widehat u+\widetilde u)}{\partial z^{2}} F\,dz}\\- \biggl(\delta\: \mathcal{G}\frac{\partial h}{\partial x}-\frac{\delta^{3}}{Ca}\frac{\partial^{3} h}{\partial x^{3}} \biggr) \int_{-1}^{h} F\,dz
+\int_{-1}^{h} \delta\, \mathcal{D}\left(\frac{\partial \psi}{\partial z}\right)^{2} F\,dz,
    \end{split}
\end{equation}
and the integral energy equation
\begin{equation}\label{eq4_12}
\int_{-1}^{h}  \delta \Bigl(\frac{\partial \widehat{T}}{\partial t}+ \widehat{u}\frac{\partial \widehat{T}}{\partial x} +\widehat{w}\frac{\partial \widehat{T}}{\partial z}\Bigr) \:\mathcal{W} \,dz= \boxed{\int_{-1}^{h} \frac{\partial^2 }{\partial z^2}(\widehat T+ \widetilde T)\: \mathcal{W} \,dz},
\end{equation}
\end{subequations}
where the unknown corrections, $\tilde{u}$ and $\tilde{T}$, only appear in the boxed terms, expressing wall-normal diffusion. All other places, $\tilde{u}$ and $\tilde{T}$ drop out due to truncation at $\mathcal{O}(\delta)$. The weight functions, $F$ and $\mathcal{W}$, are chosen such as to cancel $\tilde{u}$ and $\tilde{T}$ from the boxed terms in \eqref{eq4_11} and \eqref{eq4_12}. Integration by parts of these boxed terms yields, 
\begin{subequations}
\begin{equation}
\begin{split}
    \int_{-1}^{h} \delta\, Re \left(\frac{\partial \widehat{u}}{\partial t}+\widehat{u} \frac{\partial \widehat{u}}{\partial x}+\widehat{w} \frac{\partial \widehat{u}}{\partial z}\right) F\,dz=
    \boxed{ (F \frac{\partial \widehat u}{\partial z})\bigg\vert_{z=h}-\left(F\frac{\partial \widehat u}{\partial z}\right)\bigg\vert_{z=-1}-\left(\frac{\partial F}{\partial z} \widehat u \right)\bigg\vert_{z=h}+\left(\frac{\partial F}{\partial z} \widehat u \right)\bigg\vert_{z=-1}} \\+\boxed{ (F\widetilde u)\bigg\vert_{z=h}-\left(F\frac{\partial \widetilde u}{\partial z}\right)\bigg\vert_{z=-1}-\left(\frac{\partial F}{\partial z} \widetilde u \right)\bigg\vert_{z=h}+\left(\frac{\partial F}{\partial z} \widetilde u \right)\bigg\vert_{z=-1}}+ \int_{-1}^{h} \frac{\partial^{2} F}{\partial z^{2}} \widehat u\,dz+ \int_{-1}^{h} \frac{\partial^{2} F}{\partial z^{2}} \widetilde u\,dz\\- \biggl(\delta\: \mathcal{G}\frac{\partial h}{\partial x}-\frac{\delta^{3}}{Ca}\frac{\partial^{3} h}{\partial x^{3}} \biggr) \int_{-1}^{h} F\,dz
    +\int_{-1}^{h} \delta\, \mathcal{D}\left(\frac{\partial \psi}{\partial z}\right)^{2} F\,dz,
\end{split}
\end{equation}
and
\begin{equation}
\begin{split}
\int_{-1}^{h}  \delta \Bigl(\frac{\partial \widehat{T}}{\partial t}+ \widehat{u}\frac{\partial \widehat{T}}{\partial x} +\widehat{w}\frac{\partial \widehat{T}}{\partial z}\Bigr) \:\mathcal{W} \,dz= \boxed{\left(\mathcal{W}\frac{\partial \widehat T}{\partial z}\right)\bigg\vert_{z=h}-\left(\mathcal{W}\frac{\partial \widehat T}{\partial z}\right)\bigg\vert_{z=-1}-\left(\widehat T\,\frac{\partial \mathcal{W}}{\partial z}\right)\bigg\vert_{z=h}+\left(\widehat T\frac{\partial \mathcal{W}}{\partial z}\right)\bigg\vert_{z=-1}}\\+ \boxed{\left(\mathcal{W}\frac{\partial \widetilde T}{\partial z}\right)\bigg\vert_{z=h}-\left(\mathcal{W}\frac{\partial \widetilde T}{\partial z}\right)\bigg\vert_{z=-1}-\left(\widetilde T \frac{\partial \mathcal{W} }{\partial z}\right)\bigg\vert_{z=h}+\left(\widetilde T \frac{\partial \mathcal{W}}{\partial z}\right)\bigg\vert_{z=-1}}+\boxed{\int_{-1}^{h} \frac{\partial^2 \mathcal{W}}{\partial z^2}(\widehat T+ \widetilde T)\:  \,dz},
\end{split}
\end{equation}
\end{subequations}

For $F$, we require
\begin{equation}\label{eq2_16}
\begin{split}
\frac{\partial^{2}F}{\partial z^{2}}=1,\quad F\big\vert_{z=-1}=0,\quad \frac{\partial F}{\partial z}\bigg\vert_{z=h(x,t)}=0,\:\:\mbox{yielding}\:\: F=\frac{1}{2} (z+1) (-2 h+z-1)
\end{split}
\end{equation}
and for $\mathcal{W}$, we require
\begin{equation}\label{eq4_21}
    \frac{\partial^{2} \mathcal{W}}{\partial z^{2}}=0,\:\:\mathcal{W}\big\vert_{z=-1}=0\:\:\:\mbox{and}\:\:\:\frac{\partial \mathcal{W}}{\partial z}\bigg\vert_{z=h(x,t)}=\mathcal{C},\:\:\mbox{yielding}\:\:\mathcal{W}=\mathcal{C}(z+1)
\end{equation}
where $\mathcal{C}$ is an arbitrary constant. For $\widetilde u$, we impose
\begin{equation}
    \widetilde u\big\vert_{z=-1}=0,\,\, \mbox{and}\,\, \widetilde u\big\vert_{z=-1}=0
\end{equation}

 As a result of the definitions of the weight functions, the boxed terms in \eqref{eq4_11} and \eqref{eq4_12} can be rewritten using integration by parts.
Then, substituting \eqref{eq4_14}, \eqref{eq4_19}, \eqref{eq2_16}, and \eqref{eq4_21} into \eqref{eq4_11} and \eqref{eq4_12}, we obtain the final integral momentum and energy equations of the WRIBL model
\begin{subequations}\label{eqWRIBL}
\begin{equation}\label{eq4_26}
\begin{split}
\delta\, Re \left\{\frac{18 q^2}{35}\frac{\partial h}{\partial x}-\frac{2\bar{h}^2}{5} \frac{\partial q}{\partial t}   -\frac{34\bar{h} q}{35} \frac{\partial q}{\partial x}\right\}
=\frac{\bar{h}^3}{3}\left\{\delta\,  \mathcal{G} \frac{\partial h}{\partial x}-\frac{\delta\,\mathcal{D}}{(\mathcal{H}-h(x,t))^3} \frac{\partial h}{\partial x}-\frac{\delta^3}{Ca}\frac{\partial ^3h}{\partial x^3}\right\}\\+\delta\, Ma \frac{\bar{h}^2}{2}\frac{\partial \theta }{\partial x}+q\\[2mm]
\end{split}
\end{equation}
\begin{equation}\label{eq4_27}
\begin{split}
\mbox{and}\\
\delta  \left\{ \frac{\bar{h}^2}{3}  \frac{\partial \theta}{\partial t}+\frac{7\bar{h}}{120}  \frac{\partial q}{\partial x} (\theta-1)+\frac{9\bar{h} q}{20}  \frac{\partial \theta}{\partial x}\right\}
     +\frac{\delta\, Ma \bar{h}^2}{40}\Bigl[(1-\theta)\Bigl(\frac{\bar{h}}{2} \frac{\partial \theta ^2}{\partial x^2}  
   +  \frac{\partial h}{\partial x} \frac{\partial \theta }{\partial x}\Bigr) - \bar{h}\Bigl(\frac{\partial \theta }{\partial x}\Bigr)^2 \Bigr]\\[2mm]=1-\theta -\bar{h} (Bi\: \theta +1),
\end{split}
\end{equation}
\end{subequations}
where $\bar{h}$=$1+h$. These equations are completed by the integrated continuity equation,
\begin{equation}\label{eq4_40}
\frac{\partial h}{\partial t}+\frac{\partial q}{\partial x}=0
\end{equation}
obtained by integrating \eqref{eq4_1} from $z=-1$ to $z=h(x,t)$, and invoking equation \eqref{CCeps2}. Thus, the final model \eqref{eqWRIBL}-\eqref{eq4_40} consists of a nonlinear system of three evolution equations in terms of the three unknowns $h(x,t)$, $q(x,t)$, and $\theta(x,t)$, where each of these unknowns are taken to be periodic in the $x-$direction. 

\par The above manipulations are effectively a weighted integration using a Petrov--Galerkin projection. The depth-integrated mass balance supplies the film-thickness evolution, while weighted projections of the momentum and energy equations supply the equations for $q$ and $\theta$. The trial fields are selected to satisfy the wall and surface conditions to the retained order; the weight functions are chosen to eliminate unknown correction fields after integration by parts. It may also be noted that equations \eqref{eqWRIBL}-\eqref{eq4_40} reduce to the equations given in \cite{kalliadasis2011falling} (cf. section Subsection~6.7.5) in the absence of electrostatic potential. We have also developed a simplified $1+\delta^{2}$ WRIBL model (cf. Supplementary material for details of the derivation) to show that the $1+\delta$ model is adequate.

\section{Nonlinear evolution due to electrostatic instability vs. Rayleigh-Taylor instability}\label{appendixc} 
\begin{figure}
\centering
\begin{subfigure}{\textwidth}
  \centering
  \includegraphics[width=12cm]{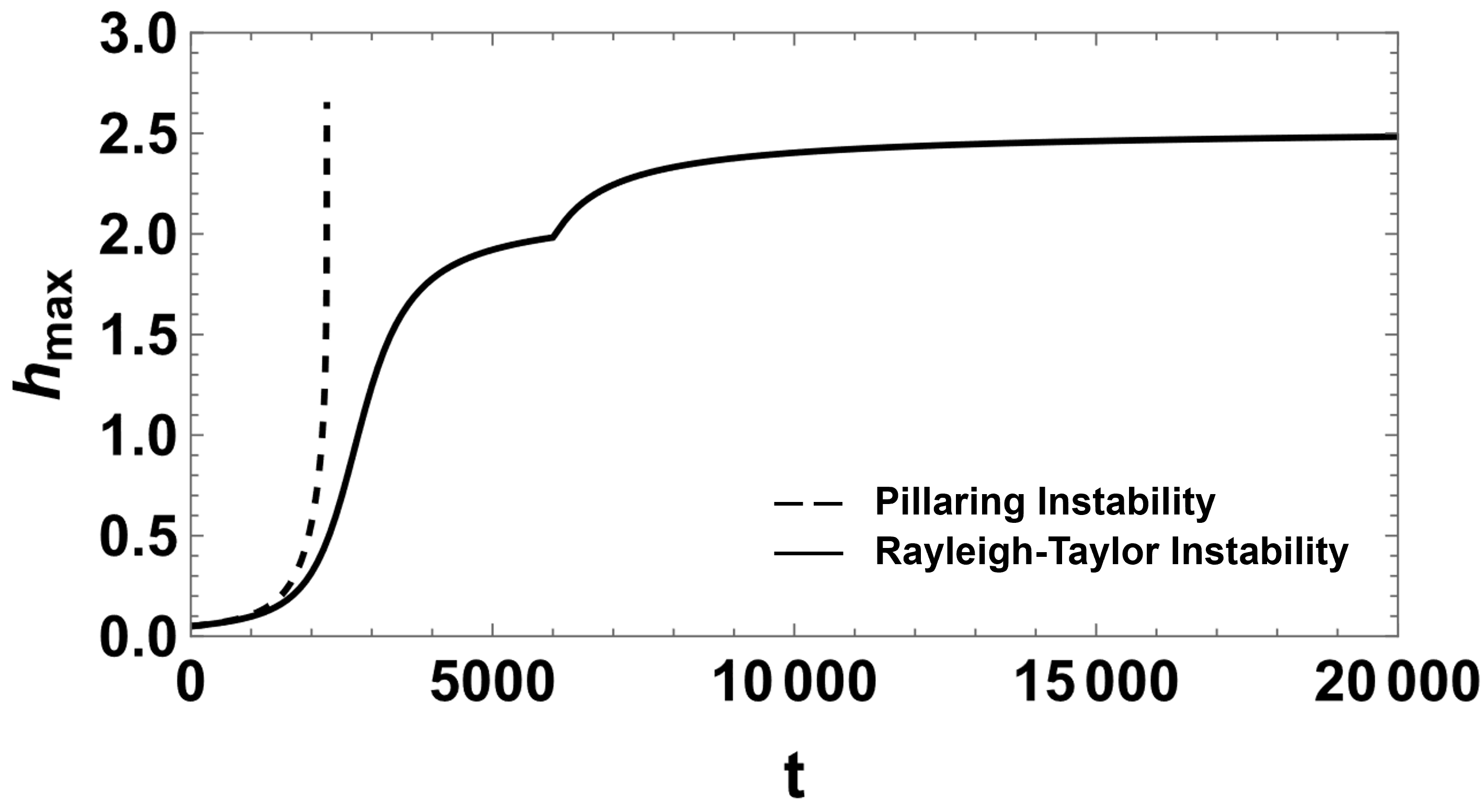}
  \caption{}
\end{subfigure}
\begin{subfigure}{\textwidth}
  \centering
 \includegraphics[width=12cm]{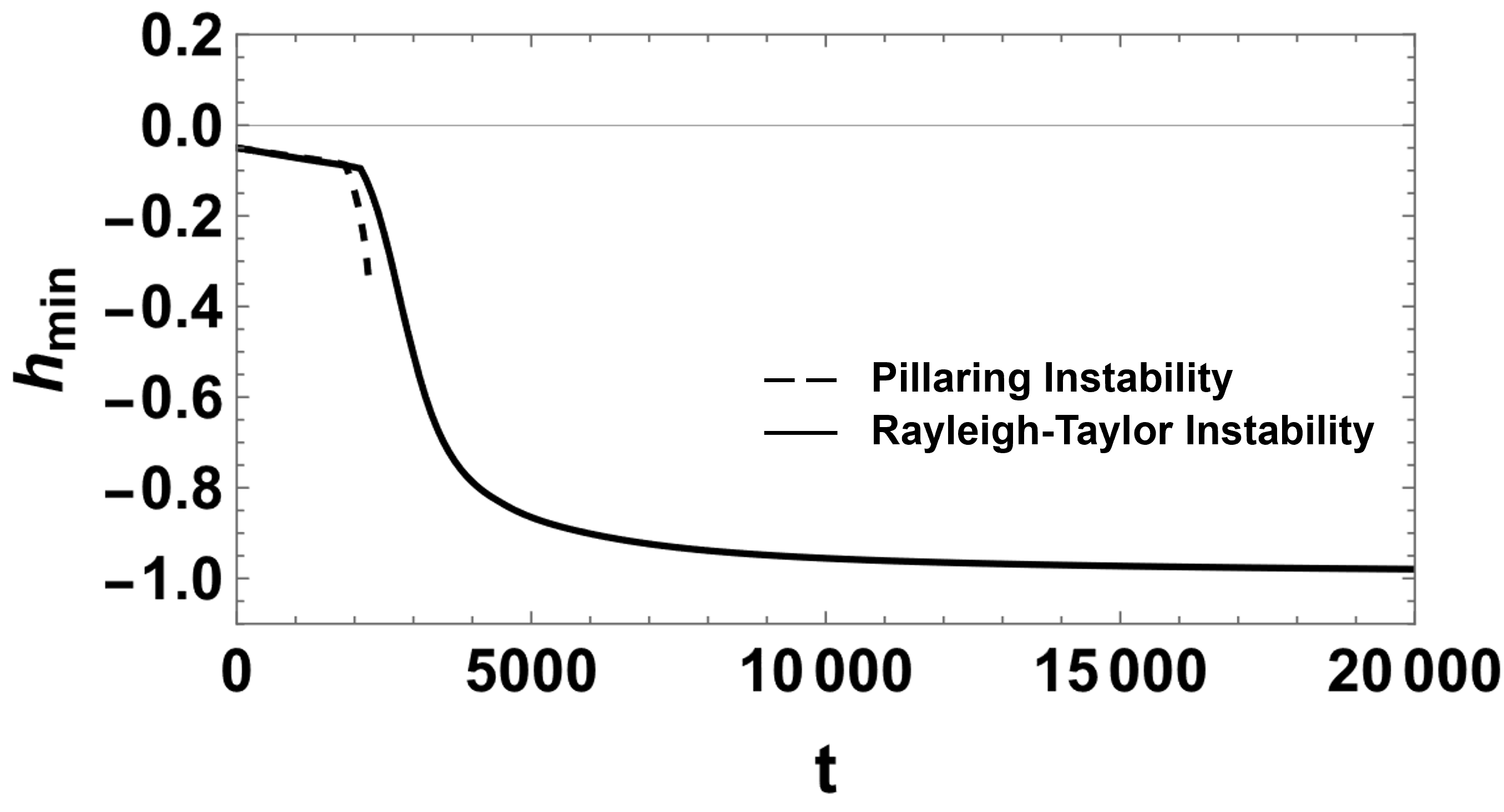}
  \caption{ } 
\end{subfigure}
\caption{(a)$h_{max}$ versus time and (b)$h_{min}$ versus time for the pure  Rayleigh-Taylor instability ($B_\mathcal{G}=0.395 ~Ca$ and $B_\mathcal{D}=0$) and electrostatic instability ($B_\mathcal{D}=10.53 ~Ca$ and $B_\mathcal{G}=0$). The following are the values of the dimensionless groups used in the plot: $Re=70$, $Ca=1/Re$, $\mathcal{H}=3$, $Bi=0$, $Pr=22.4$, $Ma=0$, and $\delta=0.1$}
\label{RT vs DC hmax}
\end{figure}
Reducing the stabilizing effect of gravity by applying an electrical potential does not make the nonlinear dynamics of a fluid subject to an unstable $B_\mathcal{G}$ equivalent to those of a fluid subject to an unstable $B_\mathcal{D}$. The distinction arises from how the forcing enters the governing equations: gravity acts as a body force, whereas the applied potential difference between the surface and the upper boundary produces a Maxwell stress at the surface. Because the upper fluid is a hydrodynamically passive gas, the proximity of the upper boundary does not affect the development of the Rayleigh-Taylor instability. In contrast, this proximity directly governs the pillaring instability because the passive gas is a perfect dielectric. The nonlinear consequences of this dependence on the distance between the surface and the upper boundary are compared with those of the purely gravity-driven Rayleigh-Taylor instability below.

The evolution of the surface under Rayleigh-Taylor instability has been described by \cite{Dietze_JFM_2018}, who observed deep interfacial deflections followed by trough buckling and subsequent sliding associated with secondary instabilities in the absence of thermocapillary stresses. The pre-buckling behavior is evident in Figure~\ref{RT vs DC hmax}, where the time histories of $h_{\max}$ and $h_{\min}$ show large interfacial deflections that approach "saturation". In contrast, during pillaring, the crest is drawn toward the upper boundary, increasing the Maxwell stress at the surface and reinforcing its upward motion. This positive feedback produces a rapidly rising crest that narrows as the local electric field intensifies, while the troughs widen (cf.\ Figures~\ref{fig3a} and~\ref{fig3b}). As shown in Figure~\ref{RT vs DC hmax}, this behavior differs markedly from that of the Rayleigh-Taylor instability. Therefore, although an applied electrical potential can reduce gravitational stabilization, sufficiently strong electrical forcing produces instability dynamics that differ fundamentally from those of the Rayleigh–Taylor instability.

\bibliographystyle{jfm}
\bibliography{jfm}

\end{document}